%% file: entropy_bounds_lemma16.tex
\documentclass[12pt,journal,onecolumn]{IEEEtran}
\usepackage[T1]{fontenc}
\usepackage[utf8]{inputenc}
\usepackage{amsmath,amssymb,amsthm,mathtools,bm,graphicx,needspace,placeins,cite}
\usepackage[hidelinks,hypertexnames=false]{hyperref}
\hypersetup{pdftitle={An Entropy Inequality for Coordinatewise Injective Functions},
            pdfauthor={Shaocheng Liu and Qi Chen},
            pdfkeywords={Coordinatewise injective functions, entropy region, majorization}}
\newcommand{\threeface}{\langle U^{13}_{1,2},U^{23}_{1,2},U_{2,3}\rangle}
\ifdefined\pdfgentounicode
  \input{glyphtounicode}
  \InputIfFileExists{glyphtounicode-cmex.tex}{}{}
  \pdfglyphtounicode{summationtext}{2211}
  \pdfglyphtounicode{summationdisplay}{2211}
  \pdfglyphtounicode{parenleftbigg}{0028}
  \pdfglyphtounicode{parenrightbigg}{0029}
  \pdfglyphtounicode{braceleftbigg}{007B}
  \pdfglyphtounicode{bracerightbigg}{007D}
\fi
\newtheorem{theorem}{Theorem}
\newtheorem{lemma}[theorem]{Lemma}
\newtheorem{proposition}[theorem]{Proposition}
\newtheorem{corollary}[theorem]{Corollary}

\theoremstyle{definition}
\newtheorem{definition}[theorem]{Definition}
\theoremstyle{remark}
\newtheorem{remark}[theorem]{Remark}
\theoremstyle{definition}
\newtheorem{example}[theorem]{Example}

\newcommand{\Fface}{F}
\newcommand{\h}{\mathbf h}

\newcommand{\firstfigure}{%
  \begin{picture}(528,180)%
    \put(0,0){\includegraphics{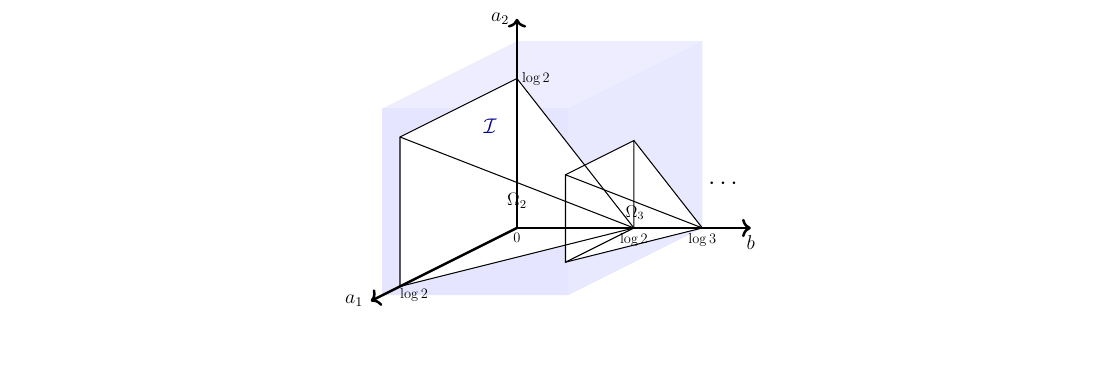}}%
    \put(0,12.888){\makebox[528bp][c]{\normalsize
      Fig.~\thefigure: The inner bound $\mathcal I$ and the regions
      $\Omega_k$, $k\ge2$, left unresolved by $\mathcal I$.}}%
  \end{picture}%
}
\newcommand{\thirdfigure}{%
  \begin{picture}(528,310)%
    \put(0,0){\includegraphics{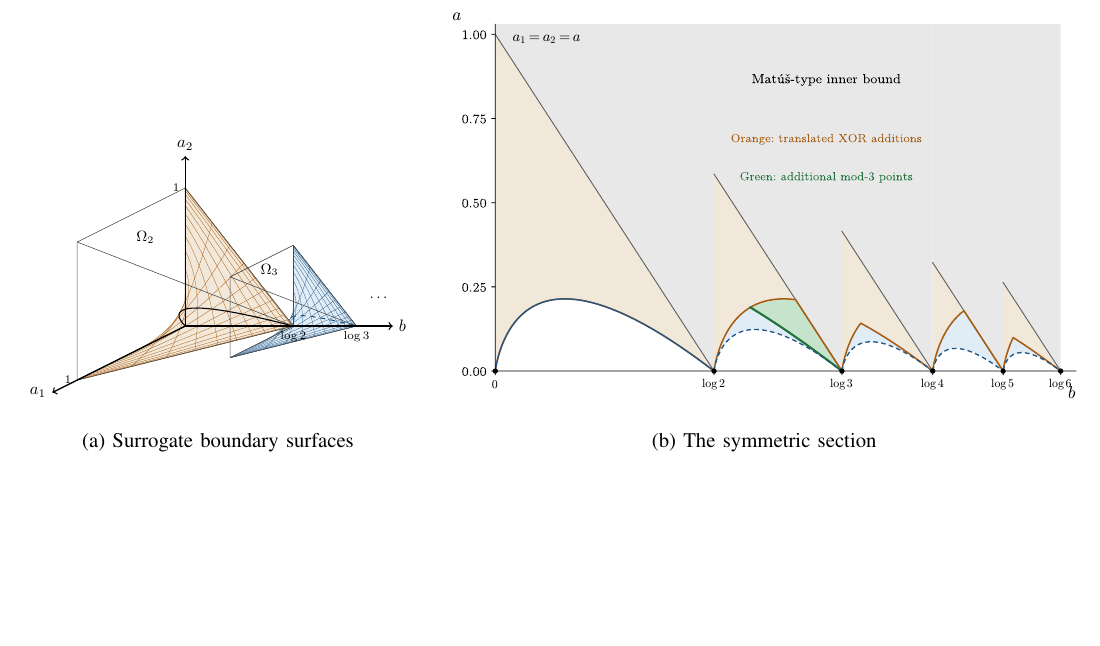}}%
    \put(6.965,76.207){\parbox[t]{514.07bp}{\fontsize{12pt}{13.868bp}\selectfont
      Fig.~\thefigure: Inner and outer bounds on $F$.
      (a) The surrogate equality surfaces in $\Omega_2$ and $\Omega_3$.
      (b) The section $a_1=a_2=a$ up to $b=\log 6$.
      Gray denotes the Mat\'u\v{s}-type inner bound, beige the additional region
      supplied by translated XOR, and green the additional region supplied by
      modulo-three addition. The bounds shown leave the light-blue region undecided.
      Points strictly below the blue outer-bound curves are non-entropic.
      XOR attains the curve in the first strip. Except at the endpoints,
      vectors on the dashed curves are non-entropic by
      Proposition~\ref{prop:high-strip-nonattainment}.}}%
  \end{picture}%
}
\newcommand{\originalfigure}[1]{%
  \begin{figure}[!htbp]
    \centering
    \refstepcounter{figure}%
    \ifcase#1\relax
      \or\label{fig:inner1}\or\label{fig.3}%
      \or\label{fig:surrogate-outer}\or\label{fig:mod3-improvement}%
      \or\label{fig:integer-epi-iid}%
    \fi
    \makebox[\linewidth][c]{%
      \begingroup
      \setlength{\unitlength}{1bp}%
      \ifnum#1=1\firstfigure
      \else\ifnum#1=3\thirdfigure
      \else
        \ifnum#1=4%
          \begin{picture}(0,0)%
            \put(501,32){\hyperref[eq:mod3-symmetric-curve]{\phantom{\rule{16bp}{12bp}}}}%
          \end{picture}%
        \fi
        \includegraphics{figures/fig#1.pdf}%
      \fi\fi
      \endgroup}%
  \end{figure}%
}
\begin{document}
\pagestyle{headings}
\input{frontmatter.tex}
\makeatletter
\def\thm@space@setup{%
  \thm@preskip=10pt plus 2pt minus 2pt
  \thm@postskip=6pt plus 1pt minus 1pt}
\makeatother
\setlength{\emergencystretch}{10pt}
\setlength{\abovedisplayskip}{8.5pt plus 2pt minus 2pt}
\setlength{\belowdisplayskip}{8.5pt plus 2pt minus 2pt}
\setlength{\abovedisplayshortskip}{3pt plus 2pt}
\setlength{\belowdisplayshortskip}{6pt plus 2pt minus 1pt}
\setlength{\jot}{3.5pt}
\setlength{\textfloatsep}{14pt plus 2pt minus 2pt}
\setlength{\intextsep}{12pt plus 2pt minus 2pt}
\clubpenalty=5000
\widowpenalty=5000
\input{parts/introduction.tex}
\input{parts/early.tex}
\setlength{\abovedisplayskip}{10pt plus 2pt minus 2pt}
\setlength{\belowdisplayskip}{10pt plus 2pt minus 2pt}
\setlength{\abovedisplayshortskip}{4pt plus 2pt}
\setlength{\belowdisplayshortskip}{7pt plus 2pt minus 1pt}
\input{parts/surrogate.tex}
\FloatBarrier
\clearpage
\input{parts/layer.tex}

\input{parts/bound.tex}
\input{parts/face.tex}
\input{parts/conclusion.tex}
\input{parts/appendices.tex}

\Needspace{6\baselineskip}
\pdfbookmark[1]{Acknowledgment}{statement.ai}
\input{ai_statement.tex}
\Needspace{26\baselineskip}

\input{bibliography.tex}
\end{document}

%% file: frontmatter.tex
\title{\fontsize{20.5}{24.5}\selectfont
An Entropy Inequality for Coordinatewise Injective Functions}
\author{Shaocheng Liu and Qi Chen}
\maketitle

\begin{abstract}
Let $X$ and $Y$ be independent finite-valued random variables, and let
$\mathsf f$ be injective in each argument. For each integer $k\geq1$
and $0\le t\le1$, let $\mathbf c_k(t)$ be the mixture of the uniform
distributions on $\{1,\ldots,k\}$ and $\{1,\ldots,k+1\}$ with weights
$t$ and $1-t$, respectively, extending the first distribution by zero.
We prove that
\addtolength{\abovedisplayskip}{3.9pt}%
\addtolength{\belowdisplayskip}{3.9pt}%
\[
  \mathsf H(\mathsf f(X,Y))\geq \mathsf H(\mathbf c_k(uv))
\]
whenever $\mathsf H(X)=\mathsf H(\mathbf c_k(u))$ and
$\mathsf H(Y)=\mathsf H(\mathbf c_k(v))$ for some $u,v\in[0,1]$.
For $k=1$, this inequality admits an equivalent formulation in terms
of Mrs.~Gerber's function. In particular, among all independent
finite-valued random variables with prescribed entropies of at most
one bit each and all functions injective in each argument, binary XOR
minimizes the output entropy. As a consequence, we obtain an outer
bound on the entropic region on the three-dimensional face
$\threeface$ of the polymatroidal region $\Gamma_3$, together with
an exact characterization when both input entropies are at most one bit.
\end{abstract}

%% file: parts/introduction.tex
\section{Introduction}\label{sec:introduction}

A sender observes independent finite-valued messages $X$ and $Y$ and broadcasts
$Z=\mathsf f(X,Y)$. One receiver knows $X$ and wants $Y$, while the
other knows $Y$ and wants $X$. Both can decode without error precisely when
$\mathsf f$ is injective in each argument on the product of the message
supports. We measure entropy in bits.
Given only $\mathsf H(X)$ and $\mathsf H(Y)$, how small can $\mathsf H(Z)$ be?
We give a lower bound and determine exactly when it exceeds the larger
of the two input entropies.
Among all independent finite-valued random variables with prescribed
entropies of at most one bit each, and all functions injective in each
argument, the minimum output entropy is attained by \hyperref[thm:gerber]{binary XOR}.
Theorem~\ref{thm:gerber} identifies this minimum with
Mrs.~Gerber's function.

The problem leads to a three-dimensional face $F$ of the polymatroidal
region $\Gamma_3$. Let~\mbox{$N_n=\{1,\ldots,n\}$}.
The \emph{entropy function} $\mathbf h$ of a finite-valued random vector
$(X_1,\ldots,X_n)$ assigns to each $A\subseteq N_n$ the joint entropy
of the variables indexed by $A$.
Since $\mathbf h(\emptyset)=0$, its values on nonempty subsets identify
$\mathbf h$ with a vector in $\mathbb R^{2^n-1}$.
These vectors form the entropy region $\Gamma_n^*$.
For $A,B\subseteq N_n$, we have
\begin{align}
 \mathbf h(A)&\ge 0,\\
 \mathbf h(A)&\le\mathbf h(B),\qquad \text{if } A\subseteq B,\\
 \mathbf h(A)+\mathbf h(B)&\ge\mathbf h(A\cap B)+\mathbf h(A\cup B).
\end{align}
These inequalities express nonnegativity, monotonicity, and submodularity,
respectively. Together with $\mathbf h(\emptyset)=0$, they define the
polymatroidal region $\Gamma_n$, a closed polyhedral cone.
Thus $\Gamma_n^*\subseteq\overline{\Gamma_n^*}\subseteq\Gamma_n$.
We call a vector in $\Gamma_n^*$ \emph{entropic} and one in
$\overline{\Gamma_n^*}$ \emph{almost entropic}.
The inequalities that follow from the polymatroidal axioms are called
Shannon-type inequalities. For $n\ge 4$, the Zhang--Yeung
inequality~\cite{zhangyeung1998} shows that the Shannon outer bound
$\Gamma_n$ strictly contains $\overline{\Gamma_n^*}$.

A complementary approach is to impose information equalities and ask
which vectors on the resulting faces of $\Gamma_n$ are entropic.
Mat\'u\v{s}~\cite{matus2006} and Chen and Yeung~\cite{chenyeung2012}
characterized the entropic vectors on the two nontrivial types of
two-dimensional faces of $\Gamma_3$. Higher-dimensional faces of
$\Gamma_3$ have been studied in~\cite{tiwarithakor2019,thakorsaleem2022,thakortiwari2025,lewisetal2025}.
For $\Gamma_4$, the characterization is now complete for all $59$ symmetry
types of two-dimensional faces. Parts~I and~II~\cite{liuchen2026part1,liuchencheng2026part2}
settled $57$ cases. In Part~III, Liu and Chen~\cite{liuchen2026part3}
resolved the remaining two by studying two facets of a common
three-dimensional face of $\Gamma_4$.

\newpage
Following~\cite{liuchen2026part3}, we use angle brackets to denote the cone
generated by the rank functions of the indicated matroids. The face $F$
associated with the recovery problem has the two representations
\begin{equation}
 F=\threeface=\left\{\mathbf h\in\Gamma_3:
 \begin{array}{@{}l@{}}
 \mathbf h(N_3)=\mathbf h(N_3\setminus\{i\}),\quad i\in N_3,\\
 \mathbf h(\{1,2\})=\mathbf h(\{1\})+\mathbf h(\{2\})
 \end{array}\right\}.
 \label{eq:intro-face}
\end{equation}
Here $U^{13}_{1,2}$ and $U^{23}_{1,2}$ are the rank-one uniform matroids on
$\{1,3\}$ and $\{2,3\}$, respectively, each extended by a loop on the remaining
element. The matroid $U_{2,3}$ is uniform of rank two on $\{1,2,3\}$.

The entropy function of $(X_1,X_2,X_3)$ belongs to $F$ if and only if
\begin{equation}
 \mathsf H(X_1\mid X_2,X_3)=\mathsf H(X_2\mid X_1,X_3)
 =\mathsf H(X_3\mid X_1,X_2)=0,\qquad \mathsf I(X_1;X_2)=0.
 \label{eq:intro-constraints}
\end{equation}
Here $\mathsf I$ denotes mutual information. The last equality states
that $X_1$ and $X_2$ are independent. Under this condition, the first
three equalities hold precisely when $X_3=\mathsf f(X_1,X_2)$ for some
\emph{coordinatewise injective} function on the product of their supports.
Such functions also arise in
deterministic interference channels~\cite{Gamal2011}.

Since $\mathsf H(Z\mid Y)=\mathsf H(X)$ and $\mathsf H(Z\mid X)=\mathsf H(Y)$,
the output entropy is at least the larger of the two input entropies.
Theorem~\ref{thm:output-entropy-bound} strengthens this bound precisely when
$\mathsf H(X)$ and $\mathsf H(Y)$ lie in the same open
\emph{entropy strip} $(\log k,\log(k+1))$ for some integer $k\ge1$,
where $\log=\log_2$. For each integer $j\ge1$, let $\mathbf u_j$ be
uniform on $\{1,\ldots,j\}$. Put
$\mathbf c_k(u)=u\mathbf u_k+(1-u)\mathbf u_{k+1}$, $0\le u\le1$,
padding $\mathbf u_k$ with a zero. In the $k$th strip, choose the unique
$u,v\in(0,1)$ such that $\mathsf H(\mathbf c_k(u))=\mathsf H(X)$ and
$\mathsf H(\mathbf c_k(v))=\mathsf H(Y)$. Then
\begin{equation}
 \mathsf H(\mathsf f(X,Y))\ge\mathsf H(\mathbf c_k(uv))
 >\max\{\mathsf H(X),\mathsf H(Y)\}.
 \label{eq:intro-bound}
\end{equation}
If no open strip contains both input entropies, every vector on $F$ with these entropies is entropic.

Jog and Anantharam~\cite{joganantharam2014} determined the minimum entropy
of the product of two independent random variables taking values in a
group of order $2^n$. When both input entropies are at most one bit,
this minimum is attained by binary XOR. A natural question is whether a
smaller output entropy can be obtained by allowing arbitrary finite
alphabets and arbitrary functions injective in each argument.
Theorem~\ref{thm:gerber} shows that the answer is negative.

When $\mathsf H(X)\le1$ and $\mathsf H(Y)\le1$, an equivalent form of the bound for $k=1$ is
\[
 \mathsf H(\mathsf f(X,Y))\ge
 h_2\!\left(h_2^{-1}(\mathsf H(X))\star h_2^{-1}(\mathsf H(Y))\right).
\]
Here $h_2$ is the binary entropy function, $h_2^{-1}$ takes values in
$[0,1/2]$, and $\star$ denotes binary convolution. Mrs.~Gerber's function
on the right gives the entropy of the XOR of two independent binary
inputs with the prescribed entropies. By
Theorem~\ref{thm:face-characterization} and the inner bound in
Section~\ref{sec:problem}, $\mathsf H(Z)$ can take every value from this
minimum to $\mathsf H(X)+\mathsf H(Y)$. This characterizes the entropic
vectors on $F$ in this range.

At higher entropies the group structure can yield a stronger bound.
For $k\ge2$, Proposition~\ref{prop:high-strip-nonattainment} shows that
the first inequality in~\eqref{eq:intro-bound} is strict whenever both input
entropies lie in the $k$th open strip. The exact boundary of the entropic
region on $F$ in these strips remains open.

Section~\ref{sec:problem} describes $F$ and the inner bound
from its two-dimensional subfaces.
Section~\ref{sec:bounds} uses bipartite $b$-matchings. As the capacity increases,
successive differences of the optimal weights form a distribution that majorizes
every admissible output law. An explicit surrogate majorizes it in turn.
Section~\ref{sec:sharp-surrogate} minimizes the
surrogate entropy at fixed input entropies. The key observation is that
the surrogate operation becomes multiplication in layer coordinates.
Section~\ref{sec:face-characterization} derives the bound and characterizes
the entropic vectors on $F$ when both input entropies are at most one bit.
We extend the XOR construction to higher entropies by translation and
illustrate numerically how addition modulo three improves the resulting
inner bound.

Section~\ref{subsec:applications} applies the bound to two-receiver
zero-error index coding and compares it with discrete entropy power
inequalities. For the sum of two independent, identically distributed
integer-valued random variables, our bound improves on that of
Haghighatshoar, Abbe, and Telatar when each input has entropy half a bit.
Their bound is stronger at high entropies.
Section~\ref{sec:conclusion} concludes the paper. The appendices
contain the technical proofs.
\newpage

%% file: parts/early.tex
\section{Problem Formulation}\label{sec:problem}
All random variables have finite alphabets. We write $\ln$ for the natural logarithm.
For a probability vector $\mathbf p=(p_1,\ldots,p_n)$, write
$\mathsf H(\mathbf p)=-\sum_{i=1}^n p_i\log p_i$, with $0\log0=0$.
For $p\in[0,1]$, define the binary entropy $h_2(p)=-p\log p-(1-p)\log(1-p)$ and let
$h_2^{-1}:[0,1]\to[0,1/2]$ be the inverse of $h_2$ restricted to $[0,1/2]$.
For each positive integer $n$, let
\begin{equation}
  \Delta_n=\left\{\mathbf p\in\mathbb R_{\geq0}^n:
    p_1\geq\cdots\geq p_n,\ \sum_{i=1}^n p_i=1\right\}.
\end{equation}

\begin{lemma}[{[\citen{yeung2008information}, Lemma~15.3]}]\label{lem:sum-entropic}
For any $\h_1,\h_2\in\Gamma_n^*$, $\h_1+\h_2\in\Gamma_n^*$.
\end{lemma}

\subsection{The Three-Dimensional Face} \label{suba}
For $S\subseteq N_n$, $m=|S|$ and $k\in\{0,\ldots,m\}$,
let $U^S_{k,m}$ denote the rank-$k$ uniform matroid on $S$,
extended to $N_n$ by adjoining the elements of $N_n\setminus S$
as loops. We identify its rank function $\mathbf r_{U^S_{k,m}}$ with the vector
of its values on nonempty subsets of $N_n$. For $A\subseteq N_n$,
$\mathbf r_{U^S_{k,m}}(A)=\min\{k,|A\cap S|\}$. When $S=N_n$, we omit the superscript and write $U_{k,n}$.

The face $F$ defined by \eqref{eq:intro-face} has the extreme-ray
representation $F=\operatorname{cone}\{\mathbf r_{U^{13}_{1,2}},
\mathbf r_{U^{23}_{1,2}},\mathbf r_{U_{2,3}}\}$.
Thus, every $\mathbf h\in F$ can be uniquely expressed as
\[
  \mathbf h=a_1\mathbf r_{U^{13}_{1,2}}+a_2\mathbf r_{U^{23}_{1,2}}
    +b\mathbf r_{U_{2,3}},\qquad a_1,a_2,b\geq0.
\]
We thus identify $F$ with $\mathbb R_{\geq0}^3$ via the coordinates $(a_1,a_2,b)$.
If $\mathbf h$ is the entropy function of $(X_1,X_2,X_3)$, then
\begin{equation}
\mathsf H(X_1)=a_1+b,\qquad
\mathsf H(X_2)=a_2+b,\qquad
\mathsf H(X_3)=a_1+a_2+b.
\label{eq:face-entropies}
\end{equation}

We next describe a natural inner bound on the entropic region of this three-dimensional face. Consider the two-dimensional face obtained by setting $a_2=0$, namely, $\langle U^{13}_{1,2},U_{2,3}\rangle$.
The entropic region of this face has been characterized in \cite{matus2006}. In terms of the coordinates $(a_1,b)$ used here, a vector is entropic if and only if $a_1+b\geq \log \left\lceil 2^b\right\rceil$. Equivalently, for each integer $k\geq2$,
\begin{equation}
  a_1+b\geq\log k\qquad\text{for }\log(k-1)<b\leq\log k.
\end{equation}
By symmetry, the same characterization applies to the two-dimensional face $\langle U^{23}_{1,2},U_{2,3}\rangle$. Thus, for $\log(k-1)<b\leq\log k$, a vector on this face is entropic if and only if $a_2+b\geq\log k$.

These two-dimensional characterizations also give an inner bound on $\Fface$. Indeed, every nonnegative multiple of $\mathbf r_{U^{13}_{1,2}}$ or $\mathbf r_{U^{23}_{1,2}}$ is entropic, and the sum of two
entropic vectors is again entropic by Lemma~\ref{lem:sum-entropic}. Hence, every entropic vector on $\langle U^{13}_{1,2},U_{2,3}\rangle$ remains entropic after adding an arbitrary nonnegative multiple of $\mathbf r_{U^{23}_{1,2}}$. Similarly, every entropic vector on $\langle U^{23}_{1,2},U_{2,3}\rangle$ remains entropic after adding an arbitrary nonnegative multiple of $\mathbf r_{U^{13}_{1,2}}$.
Consequently, for any $k\geq2$ and $\log(k-1)<b\leq\log k$, a vector $(a_1,a_2,b)\in\Fface$ is known to be entropic if
\begin{align}
  a_1+b\geq\log k
  \qquad\text{or}\qquad
  a_2+b\geq\log k.
  \label{eq:known-inner}
\end{align}
The only vectors not covered by this construction are therefore those
for which both inequalities in \eqref{eq:known-inner} fail.
For each $k\geq2$, let $\Omega_k$ denote the corresponding region
and let $\mathcal I$ denote the inner bound obtained from the two-dimensional
characterizations. Then
\begin{align}
  \Omega_k&=\{(a_1,a_2,b)\in\mathbb R_{\geq0}^3:
    \log(k-1)<b<\log k,\ 0\leq a_1<\log k-b,\ 0\leq a_2<\log k-b\},
    \label{eq:gap}\\
  \mathcal I&=\mathbb R_{\geq0}^3\setminus\bigcup_{k\geq2}\Omega_k.
    \label{eq:initial-inner}
\end{align}
Figure~\ref{fig:inner1} shows the inner bound $\mathcal I$ and the regions
$\Omega_k$ for $k\geq2$.

\originalfigure{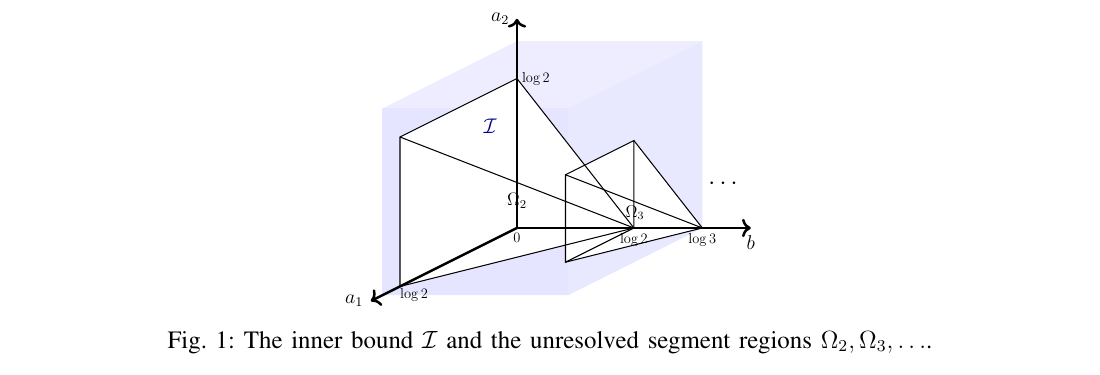}

We obtain an outer bound for all the remaining regions.
For each integer $k\geq1$, if $(a_1,a_2,b)\in\Omega_{k+1}$, then
$a_1+b,a_2+b\in(\log k,\log(k+1))$ by \eqref{eq:gap}.
In particular, in $\Omega_2$ both input entropies are less than one bit
by \eqref{eq:face-entropies}. We will derive a binary-XOR inner bound for
$\Omega_2$ and show that it is tight, thereby obtaining a tight nonlinear
boundary of the entropic region on this face.

\subsection{Coordinatewise Injective Functions}

\begin{definition}[Coordinatewise injective function]\label{def:coord-inj}
Let $\mathcal X,\mathcal Y,\mathcal Z$ be finite sets. A function
$\mathsf f:\mathcal X\times\mathcal Y\to\mathcal Z$ is called \emph{coordinatewise injective} if, for every fixed $x\in\mathcal X$, the map $y\mapsto \mathsf f(x,y)$ is injective and, for every fixed $y\in\mathcal Y$, the map $x\mapsto \mathsf f(x,y)$ is injective.
\end{definition}
\begin{remark}
  A coordinatewise injective function $\mathsf f:\mathcal X\times\mathcal Y\to\mathcal Z$
  can be represented by the array whose $(x,y)$-entry is $\mathsf f(x,y)$.
  The function is coordinatewise injective if and only if no symbol occurs
  twice in a row or column. Such an array is called a Latin array.
  When $|\mathcal X|\leq|\mathcal Y|=|\mathcal Z|$, it is a Latin rectangle,
  and when $|\mathcal X|=|\mathcal Y|=|\mathcal Z|$, it is a Latin square.
\end{remark}
\begin{proposition}[Functional representation of the face]\label{prop:face-representation}
Let $(X_1,X_2,X_3)$ be a random vector. Its entropy function
belongs to $\Fface$ if and only if $X_1$ and $X_2$ are independent and
there exists a coordinatewise injective function
$\mathsf f:\operatorname{supp}(X_1)\times\operatorname{supp}(X_2)\to\operatorname{supp}(X_3)$
such that $X_3=\mathsf f(X_1,X_2)$ almost surely.
\end{proposition}
\begin{proof}
By \eqref{eq:intro-constraints}, each $X_i$, $i\in N_3$,
is a function of the other two random variables. In particular,
$X_3=\mathsf f(X_1,X_2)$ for some function $\mathsf f$. Since $\mathsf I(X_1;X_2)=0$, every pair of support points of $X_1$ and $X_2$ occurs with positive probability. Hence $\mathsf f(x,\cdot)$ and $\mathsf f(\cdot,y)$ must both be injective. Otherwise one of the two conditional entropies $\mathsf H(X_1\mid X_2,X_3)$ and $\mathsf H(X_2\mid X_1,X_3)$ would be positive. The converse follows immediately from independence and the two injectivity properties.
\end{proof}

\section{Majorization and Surrogate Bounds}\label{sec:bounds}
\subsection{Majorization Bound}\label{sec:majorization}
We first derive a universal entropy lower bound for a fixed pair of input distributions. The argument converts coordinatewise injectivity into row and column capacities of a bipartite matching problem.

\begin{definition}[Majorization]
  Let $\mathbf p,\mathbf q\in\mathbb R^n$ have non-increasing coordinates with
  $\sum_{i=1}^n p_i=\sum_{i=1}^n q_i$.
  We say that $\mathbf p$ is majorized by $\mathbf q$, denoted by
  $\mathbf p\preceq\mathbf q$, if
  \[
  \sum_{i=1}^k p_i
  \leq
  \sum_{i=1}^k q_i,
  \qquad k=1,\ldots,n-1.
  \]
  When comparing probability vectors of unequal lengths, we append zeros to the shorter one.
\end{definition}

For probability distributions $\mathbf p$ and $\mathbf q$, Shannon entropy is Schur-concave \cite{Majorization}, that is, if $\mathbf p\preceq\mathbf q$, then $\mathsf H(\mathbf p)\geq \mathsf H(\mathbf q)$.

For positive integers $m,n$, let $\mathbf p=(p_1,\ldots,p_m)$ and
$\mathbf q=(q_1,\ldots,q_n)$ be probability vectors.
Cell $(i,j)$ has mass $p_iq_j$ for $i\in N_m$, $j\in N_n$.
For a binary matrix $\mathbf X=(x_{ij})\in\{0,1\}^{m\times n}$, let
$x_{ij}=1$ indicate that cell $(i,j)$ is selected.
Define $W_{\mathbf p,\mathbf q}:\mathbb Z_{\geq0}\to[0,1]$ by
\begin{equation}\label{opt1}
  W_{\mathbf p,\mathbf q}(k)
  =\max_{\mathbf X=(x_{ij})}\left\{
  \sum_{i,j}p_iq_jx_{ij}\,:\,
  \begin{alignedat}{2}
    \sum_j x_{ij}&\leq k,  &\qquad &\forall i\in N_m,\\
    \sum_i x_{ij}&\leq k,  &       &\forall j\in N_n,\\
    x_{ij}&\in\{0,1\},     &       &\forall i\in N_m,\ j\in N_n
  \end{alignedat}
  \right\}.
\end{equation}
Thus $W_{\mathbf p,\mathbf q}(k)$ is the maximum total mass of a selection
with at most $k$ cells in each row and column. Equivalently, this is a
maximum-weight $b$-matching problem on the complete bipartite graph $K_{m,n}$ with edge
weights $p_iq_j$, vertex capacity $k$, and unit edge capacities
\cite[Sec.~21.3]{Combinatorial}. The constraints in \eqref{opt1} can be rewritten as
\begin{align}
\label{poly}
\mathbf M \mathbf{x} \le k\mathbf 1_{m+n},\qquad \mathbf 0_{mn}\le \mathbf{x}\le \mathbf 1_{mn}, \qquad
\mathbf{x}\in\mathbb Z^{mn},
\end{align}
where $\mathbf M\in\{0,1\}^{(m+n)\times mn}$ is the incidence matrix
of $K_{m,n}$, with rows indexed by vertices and columns by edges.
The vector $\mathbf x\in\mathbb R^{mn}$ lists the $x_{ij}$ in the order of
the columns of $\mathbf M$. The inequalities are componentwise, and
$\mathbf 0_r,\mathbf 1_r$ are the vectors of $r$ zeros and $r$ ones, respectively.
We next show that the successive differences of $W_{\mathbf p,\mathbf q}$
form a non-increasing probability distribution.
\begin{lemma}\label{dec}
For any probability vectors $\mathbf p$ and $\mathbf q$,
the sequence $(W_{\mathbf p,\mathbf q}(k))_{k\geq0}$
is discretely concave, that is, for every integer $k\geq1$,
\[
2W_{\mathbf p,\mathbf q}(k)
\geq W_{\mathbf p,\mathbf q}(k-1)
   + W_{\mathbf p,\mathbf q}(k+1).
\]
\end{lemma}
\begin{proof}
Allowing $x_{ij}\in[0,1]$ gives the linear programming relaxation with optimal value
\begin{equation}\label{relax}
  \overline{W}_{\mathbf p,\mathbf q}(k)
  =\max_{\mathbf{x}\in\mathbb R^{mn}}\left\{
    \sum_{i,j}p_iq_jx_{ij}\,:\,
    \mathbf M\mathbf{x}\leq k\mathbf 1_{m+n},\quad
    \mathbf 0_{mn}\leq\mathbf{x}\leq\mathbf 1_{mn}
  \right\}.
\end{equation}
Let $\mathbf X_{k-1}=(x^{(k-1)}_{ij})$ and $\mathbf X_{k+1}=(x^{(k+1)}_{ij})$
in $\{0,1\}^{m\times n}$ attain $W_{\mathbf p,\mathbf q}(k-1)$ and
$W_{\mathbf p,\mathbf q}(k+1)$, respectively. Their average
$\overline{\mathbf X}_k=(\overline{x}_{ij})=\tfrac12(\mathbf X_{k-1}+\mathbf X_{k+1})\in[0,1]^{m\times n}$
has row and column sums at most $\tfrac12(k-1+k+1)=k$.
Since $\overline{x}_{ij}\in\{0,\tfrac12,1\}$, the average is feasible
in \eqref{relax}. Thus
\begin{align}
\overline{W}_{\mathbf p,\mathbf q}(k)\geq\sum_{i,j}p_iq_j\overline{x}_{ij}
&=\frac12\sum_{i,j}p_iq_jx^{(k-1)}_{ij}
+\frac12\sum_{i,j}p_iq_jx^{(k+1)}_{ij}\nonumber\\
&=\frac{W_{\mathbf p,\mathbf q}(k-1)+W_{\mathbf p,\mathbf q}(k+1)}{2}.\label{17}
\end{align}

Since $K_{m,n}$ is bipartite, its incidence matrix $\mathbf M$ is totally unimodular \cite[Theorem 18.2]{Combinatorial}.
Appending the rows of the identity matrix of order $mn$ and its negative preserves
total unimodularity. Therefore, every vertex of the feasible polytope
in \eqref{relax} is integral for integer $k$
\cite[Theorem 5.20]{Combinatorial}.
Since this polytope is nonempty and bounded, the linear
objective attains its maximum at a vertex.
Such a vertex is a $0$-$1$ vector, so $\overline{W}_{\mathbf p,\mathbf q}(k)=
W_{\mathbf p,\mathbf q}(k)$. Combining this equality with \eqref{17} completes the proof.
\end{proof}

For probability vectors $\mathbf p$ and $\mathbf q$ of lengths $m$ and $n$,
respectively, define $\mathsf S(\mathbf p,\mathbf q)\in\mathbb R^{mn}$
by the successive differences
\begin{equation}\label{eq:matching-map}
  \begin{aligned}
    \mathsf S(\mathbf p,\mathbf q)&=\mathbf w=(w_1,\ldots,w_{mn}),\\
    w_k&=W_{\mathbf p,\mathbf q}(k)-W_{\mathbf p,\mathbf q}(k-1),
       \qquad 1\leq k\leq mn.
  \end{aligned}
\end{equation}

\begin{lemma}
\label{maj}
Let $X$ and $Y$ be independent random variables on finite alphabets
$\mathcal X$ and $\mathcal Y$ of sizes $m$ and $n$, with distributions
$\mathbf p$ and $\mathbf q$, respectively.
Then $\mathsf S(\mathbf p,\mathbf q)\in\Delta_{mn}$.
For every finite set $\mathcal Z$ and every coordinatewise injective function
$\mathsf f:\mathcal X\times\mathcal Y\to\mathcal Z$, if $Z=\mathsf f(X,Y)$, then
\begin{align*}
\mathsf H(Z)\geq\mathsf H\bigl(\mathsf S(\mathbf p,\mathbf q)\bigr).
\end{align*}
\end{lemma}

\begin{proof}
Write $\mathbf w=\mathsf S(\mathbf p,\mathbf q)$.
Since every feasible solution for $W_{\mathbf p,\mathbf q}(k-1)$ is also feasible for $W_{\mathbf p,\mathbf q}(k)$, we have $W_{\mathbf p,\mathbf q}(k)\geq W_{\mathbf p,\mathbf q}(k-1)$ and so $w_k\geq 0$.
For $k=mn$, choosing $x_{ij}=1$ for all $i,j$ is feasible and attains $\sum_{i,j}p_iq_j=1$, so $W_{\mathbf p,\mathbf q}(mn)=1$, which, together with $W_{\mathbf p,\mathbf q}(0)=0$, implies $\sum_{k=1}^{mn} w_k=1$. Thus $\mathbf w=(w_1,\ldots,w_{mn})$ is a probability distribution. By Lemma~\ref{dec},
\begin{align}
    w_k=W_{\mathbf p,\mathbf q}(k)-W_{\mathbf p,\mathbf q}(k-1)\geq W_{\mathbf p,\mathbf q}(k+1)-W_{\mathbf p,\mathbf q}(k)=w_{k+1},\qquad 1\leq k<mn.
\end{align}
Thus $\mathbf w$ satisfies $w_1\geq w_2\geq \dots\geq w_{mn}$.
Relabel $\mathcal X$ and $\mathcal Y$ as $N_m$ and $N_n$.
The image of $\mathsf f$ has at most $mn$ elements. Label them in $N_{mn}$
so that the probabilities $z_\ell=\Pr(Z=\ell)$, $1\leq\ell\leq mn$,
are non-increasing, with zeros for unused labels. Thus $\mathbf z=(z_1,\ldots,z_{mn})\in\Delta_{mn}$.
For $1\leq k\leq mn$, the indicator matrix $\mathbf X_k=(x^{(k)}_{ij})\in\{0,1\}^{m\times n}$
for the first $k$ labels is given by
\begin{align}
   x^{(k)}_{ij}=\mathbf 1\{\mathsf f(i,j)\in N_k\}.
\end{align}
Coordinatewise injectivity implies that every row and every column of $\mathbf X_k$ contains at most $k$ ones, so $\mathbf X_k$ is feasible for $W_{\mathbf p,\mathbf q}(k)$. Hence
\begin{align}
  \sum_{i=1}^{k}z_i\leq W_{\mathbf p,\mathbf q}(k)=\sum_{i=1}^{k}w_i,
  \qquad 1\leq k\leq mn.
\end{align}
Therefore $\mathbf z\preceq\mathbf w$, and Schur concavity of entropy gives $\mathsf H(Z)\geq \mathsf H(\mathbf w)$.
\end{proof}

%% file: parts/surrogate.tex
\subsection{Surrogate Bound}\label{sec:surrogate}

Directly optimizing over all coordinatewise injective functions is combinatorially difficult. Instead, majorization gives a distribution
$\mathbf w=\mathsf S(\mathbf p,\mathbf q)$ that majorizes the output distribution induced by every coordinatewise injective function. Consequently,
$\mathsf H(\mathsf f(X,Y))\geq\mathsf H\bigl(\mathsf S(\mathbf p,\mathbf q)\bigr)$.

Although the distribution $\mathbf w$ is uniquely determined by
$\mathbf p$ and $\mathbf q$, the maximizers in the definition of $W_{\mathbf p,\mathbf q}(k)$
may have different combinatorial forms. The following lemma treats the case
$m=3$, $n\ge4$, and $k=2$.
\begin{lemma}\label{claim}
Let $\mathbf p\in\Delta_3$ and $\mathbf q\in\Delta_n$, $n\geq4$.
Then $W_{\mathbf p,\mathbf q}(2)=
\max\{W_{\mathbf p,\mathbf q}^{(1)}(2),W_{\mathbf p,\mathbf q}^{(2)}(2)\}$,
where
\begin{align}
W_{\mathbf p,\mathbf q}^{(1)}(2)
  &=p_1q_1+p_1q_2+p_2q_1+p_2q_3+p_3q_2+p_3q_3,\\
W_{\mathbf p,\mathbf q}^{(2)}(2)
  &=p_1q_1+p_1q_2+p_2q_1+p_2q_2+p_3q_3+p_3q_4.
\end{align}
\end{lemma}
\begin{proof}
	See Appendix~\ref{proof:claim}.
\end{proof}
The two values $W_{\mathbf p,\mathbf q}^{(1)}(2)$ and
$W_{\mathbf p,\mathbf q}^{(2)}(2)$ correspond to feasible selections
with column sums $(2,2,2)$ and $(2,2,1,1)$, respectively, omitting
zero columns. At least one is optimal, depending on $\mathbf p$ and $\mathbf q$.

To obtain an entropy bound that is easier to analyze,
we introduce a surrogate vector defined explicitly
in terms of $\mathbf p$ and $\mathbf q$.
We will show that this vector is a non-increasing
probability distribution and majorizes~$\mathbf w$.

\Needspace{12\baselineskip}
\begin{definition}[Surrogate vector]\label{def:surrogate-vector}
For integers $1\leq m\leq n$, let $\mathbf p\in\Delta_m$ and
$\mathbf q\in\Delta_n$. Set $p_i=0$ for $i>m$ and $q_i=0$ for $i>n$.
Write $P_0=Q_0=0$ and, for each integer $k\geq1$, let
$P_k=\sum_{i=1}^k p_i$ and $Q_k=\sum_{i=1}^k q_i$ be the sums of the
first $k$ coordinates of these extended vectors.
Define $W^*_{\mathbf p,\mathbf q}:\mathbb Z_{\geq0}\to\mathbb R$ by
$W^*_{\mathbf p,\mathbf q}(0)=0$ and
\[
W^*_{\mathbf p,\mathbf q}(k)
=P_kQ_k+k\sum_{i=k+1}^{n}p_iq_i,
\qquad 1\leq k\leq n.
\]
For $k>n$, set $W^*_{\mathbf p,\mathbf q}(k)=1$.
An empty sum is understood to be zero.
The surrogate map $\mathsf T:\Delta_m\times\Delta_n\to\mathbb R^n$ is defined by
\begin{equation}\label{eq:surrogate-vector}
\mathsf T(\mathbf p,\mathbf q)=\mathbf w^*=(w^*_1,\ldots,w^*_n),
\qquad\text{where}\quad
w^*_k=W^*_{\mathbf p,\mathbf q}(k)-W^*_{\mathbf p,\mathbf q}(k-1),
\quad 1\leq k\leq n.
\end{equation}
We call $\mathbf w^*$ the surrogate vector associated with
$(\mathbf p,\mathbf q)$.
\end{definition}
We now give an example to show how the surrogate vector works.
\begin{example}
Let $\mathbf p\in\Delta_3$ and $\mathbf q\in\Delta_4$. For $k=1$, the rearrangement inequality gives $W_{\mathbf p,\mathbf q}(1)=\sum_{i=1}^{3}p_iq_i$. For $k=2$, Lemma~\ref{claim} expresses $W_{\mathbf p,\mathbf q}(2)$ as the maximum of two candidate values corresponding to different combinatorial configurations. For $k=3,4$, the first $k$ columns can be selected entirely since
there are only three rows. Hence $W_{\mathbf p,\mathbf q}(k)=\sum_{i=1}^k q_i$.
For $k>4$, the value remains one.

For $k=1,3,4$, the surrogate construction agrees with the optimal value,
\begin{equation}
W^*_{\mathbf p,\mathbf q}(k)=W_{\mathbf p,\mathbf q}(k).
\end{equation}
To compare the two quantities at $k=2$, we compute the surrogate
value and subtract each of the two candidate values in Lemma~\ref{claim}.
This gives
\begin{align}
W^*_{\mathbf p,\mathbf q}(2)
  &=p_1q_1+p_1q_2+p_2q_1+p_2q_2+2p_3q_3,
    \label{eq:W2-tilde-3xn}\\
W^*_{\mathbf p,\mathbf q}(2)-W_{\mathbf p,\mathbf q}^{(1)}(2)
  &=(p_2-p_3)(q_2-q_3)\geq0,\\
W^*_{\mathbf p,\mathbf q}(2)-W_{\mathbf p,\mathbf q}^{(2)}(2)
  &=p_3(q_3-q_4)\geq0.
\end{align}
Therefore, $W^*_{\mathbf p,\mathbf q}(2)\geq W_{\mathbf p,\mathbf q}(2)$.

Figure~\ref{fig.3} illustrates the two possible forms of $W_{\mathbf p,\mathbf q}(2)$ and the auxiliary quantity $W^*_{\mathbf p,\mathbf q}(2)$.
\originalfigure{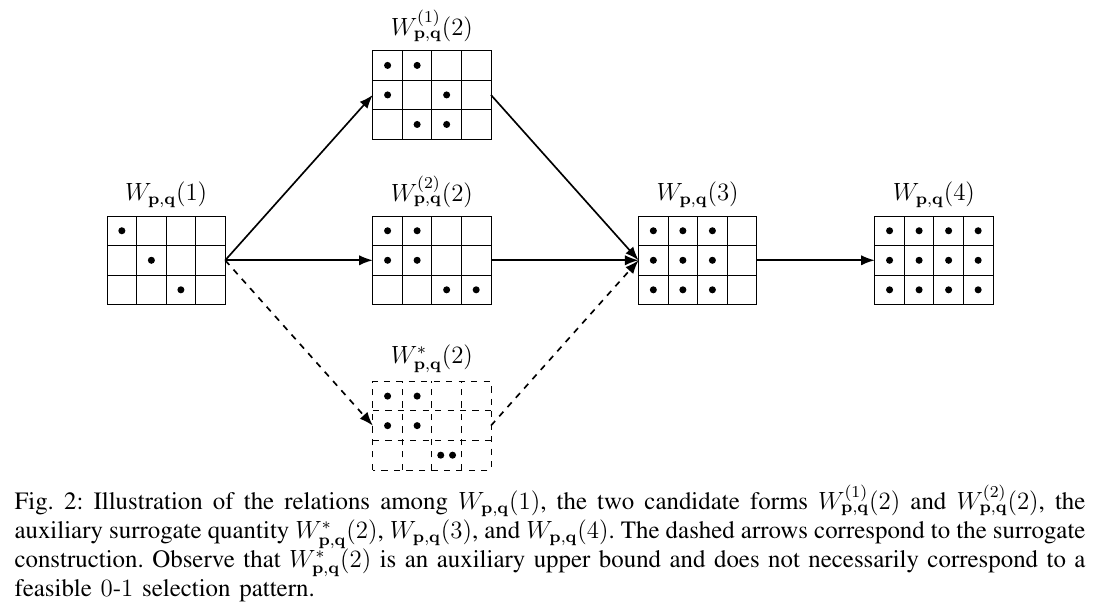}
\end{example}
\Needspace{13\baselineskip}
We now show that the surrogate vector associated with $(\mathbf p,\mathbf q)$ is a non-increasing probability distribution.
\begin{lemma}
\label{lem11}
For $\mathbf p\in\Delta_m$ and $\mathbf q\in\Delta_n$ with $m\leq n$,
the sequence $(W^*_{\mathbf p,\mathbf q}(k))_{k\geq0}$
is discretely concave, that is, for every integer $k\geq1$,
\[
2W^*_{\mathbf p,\mathbf q}(k)\geq W^*_{\mathbf p,\mathbf q}(k-1)+W^*_{\mathbf p,\mathbf q}(k+1).
\]
\end{lemma}
\begin{proof}
With zero-padding, for every integer $k\geq1$,
\[
\begin{aligned}
&2W^*_{\mathbf p,\mathbf q}(k)-W^*_{\mathbf p,\mathbf q}(k-1)
  -W^*_{\mathbf p,\mathbf q}(k+1)\\
&\qquad=(p_k-p_{k+1})Q_k+(q_k-q_{k+1})P_k
          +k(p_{k+1}q_{k+1}-p_kq_k)\\
&\qquad\geq k(p_k-p_{k+1})(q_k-q_{k+1})\geq0,
\end{aligned}
\]
where we used $P_k\geq kp_k$ and $Q_k\geq kq_k$,
together with the non-increasing order of the coordinates
of~$\mathbf p$ and~$\mathbf q$.
\end{proof}

\Needspace{11\baselineskip}
\begin{corollary}\label{cor1}
For $\mathbf p\in\Delta_m$ and $\mathbf q\in\Delta_n$ with $m\leq n$,
$\mathbf w^*=\mathsf T(\mathbf p,\mathbf q)\in\Delta_n$.
\end{corollary}
\begin{proof}
By Definition~\ref{def:surrogate-vector}, for every $1\leq k\leq n$,
\[
w^*_k
=p_k(Q_k-kq_k)+q_kP_k
+\sum_{i=k+1}^{n}p_iq_i
\geq0,
\]
since $Q_k\geq kq_k$.
Moreover, $\sum_{k=1}^{n}w^*_k
=W^*_{\mathbf p,\mathbf q}(n)-W^*_{\mathbf p,\mathbf q}(0)=1$.
Finally, Lemma~\ref{lem11} implies that the successive
differences $w^*_1,\ldots,w^*_n$ are non-increasing.
Thus $\mathbf w^*$ is a non-increasing probability distribution.
\end{proof}
With Corollary~\ref{cor1}, we therefore refer to $\mathbf w^*$ as the surrogate distribution associated with $(\mathbf p, \mathbf q)$.
\begin{lemma}\label{lem12}
Let $\mathbf p\in\Delta_m$ and $\mathbf q\in\Delta_n$ with $m\leq n$.
Then $W_{\mathbf p,\mathbf q}(k)\leq W^*_{\mathbf p,\mathbf q}(k)$
for $1\leq k\leq n$.
\end{lemma}
\begin{proof}
First let $1\leq k<m$. Let $\mathbf X=(x_{ij})$ be any feasible matrix in the definition of
$W_{\mathbf p,\mathbf q}(k)$. For $i\in N_m$, let
$t_i=\sum_{j=1}^{n}q_jx_{ij}$ be the $\mathbf q$-mass selected in row $i$. Then
\begin{equation}
\sum_{i=1}^{m}\sum_{j=1}^{n}p_iq_jx_{ij}=\sum_{i=1}^{m}p_it_i.
\end{equation}
For $0\leq r\leq m$, let $T_r=\sum_{i=1}^r t_i$ be the sum over
the first $r$ rows, with $T_0=0$.
If $1\leq r\leq k$, each row contains
at most $k$ selected entries. Since $q_1\geq\cdots\geq q_n$, we have
\begin{equation}
T_r\leq rQ_k.
\end{equation}

\Needspace{10\baselineskip}
If $k<r\leq m$, let $c_j=\sum_{i=1}^r x_{ij}$ count the selected cells
in column $j\in N_n$ among the first $r$ rows. The row and column
constraints give the following bounds on the $c_j$. We bound $T_r$ by
assigning as much weight as possible to the largest components of $\mathbf q$.
\begin{gather}
0\leq c_j\leq k,\qquad \sum_{j=1}^{n}c_j\leq rk,\\
T_r=\sum_{j=1}^{n}q_jc_j\leq k\sum_{j=1}^{r}q_j=kQ_r.
\end{gather}
Using summation by parts,
\begin{align}
\sum_{i=1}^{m}p_it_i
  &=\sum_{i=1}^{m}p_i(T_i-T_{i-1})
  =\sum_{i=1}^{m}p_iT_i-\sum_{i=1}^{m}p_iT_{i-1}\\
  &=\sum_{i=1}^{m}p_iT_i-\sum_{r=1}^{m-1}p_{r+1}T_r
  =\sum_{r=1}^{m-1}(p_r-p_{r+1})T_r+p_mT_m.
\end{align}
All coefficients on the right-hand side are nonnegative. Therefore, the
expression is bounded above by replacing each $T_r$ with its
corresponding upper bound. Consequently,
\begin{equation}
\sum_{i=1}^{m}p_it_i
\leq Q_k\sum_{i=1}^{k}p_i+k\sum_{i=k+1}^{m}p_iq_i
=P_kQ_k+k\sum_{i=k+1}^{m}p_iq_i
=W^*_{\mathbf p,\mathbf q}(k).
\end{equation}
Taking the maximum over all feasible matrices $\mathbf X$ proves
the desired inequality for $1\leq k<m$.

For $m\leq k\leq n$, selecting the first $k$ columns
entirely is feasible and attains the upper bound $Q_k$.
Hence
\begin{equation}
W_{\mathbf p,\mathbf q}(k)=W^*_{\mathbf p,\mathbf q}(k)=Q_k.
\end{equation}
This completes the proof.
\end{proof}
\begin{lemma}[Surrogate majorization bound]
\label{sug1}
Let $X$ and $Y$ be independent random variables on finite alphabets
$\mathcal X$ and $\mathcal Y$, where $|\mathcal X|=m\leq n=|\mathcal Y|$,
with distributions
$\mathbf p\in\Delta_m$ and $\mathbf q\in\Delta_n$, respectively.
Let $\mathsf S(\mathbf p,\mathbf q)$ and $\mathsf T(\mathbf p,\mathbf q)$
be the distributions in \eqref{eq:matching-map} and \eqref{eq:surrogate-vector}.
Then
$\mathsf H(\mathsf f(X,Y))\geq\mathsf H(\mathsf S(\mathbf p,\mathbf q))
 \geq\mathsf H(\mathsf T(\mathbf p,\mathbf q))$
for every coordinatewise injective function
$\mathsf f:\mathcal X\times\mathcal Y\to\mathcal Z$ with finite output alphabet $\mathcal Z$.
\end{lemma}

\begin{proof}
Write $\mathbf w=\mathsf S(\mathbf p,\mathbf q)\in\Delta_{mn}$ and
$\mathbf w^*=\mathsf T(\mathbf p,\mathbf q)\in\Delta_n$.
Since $m\leq n$, all entries can be selected when $k\geq n$.
Thus $W_{\mathbf p,\mathbf q}(k)=1$ for $k\geq n$, so $w_i=0$ for $n<i\leq mn$.
For every $1\leq k\leq n$, the definition of $\mathbf w$ and
Lemma~\ref{lem12} give
\begin{align}
w_k&=W_{\mathbf p,\mathbf q}(k)-W_{\mathbf p,\mathbf q}(k-1),\\
\sum_{i=1}^{k}w_i
  &=W_{\mathbf p,\mathbf q}(k)
    \leq W^*_{\mathbf p,\mathbf q}(k)=\sum_{i=1}^{k}w^*_i.
\end{align}
After appending zeros to $\mathbf w^*$ for comparison, both partial
sums equal one for $n\leq k\leq mn$. This gives the following majorization
and, by Lemma~\ref{maj} and Schur concavity of entropy, the desired bound.
\begin{align}
\mathsf S(\mathbf p,\mathbf q)
  &\preceq\mathsf T(\mathbf p,\mathbf q),\\
\mathsf H(\mathsf f(X,Y))
  &\geq\mathsf H\bigl(\mathsf S(\mathbf p,\mathbf q)\bigr)
   \geq\mathsf H\bigl(\mathsf T(\mathbf p,\mathbf q)\bigr).
\end{align}
This proves the result.
\end{proof}

%% file: parts/layer.tex
\section{A Sharp Entropy Bound for the Surrogate Distribution}
\label{sec:sharp-surrogate}

In this section, we determine the minimum entropy of the
surrogate distribution when the two input entropies are fixed
in the same interval $(\log k,\log(k+1))$.  Whenever vectors of different lengths are added or subtracted,
we append zeros to the end of the shorter vector so that their
lengths agree.

For each integer $j\geq1$, let $\mathbf u_j\in\Delta_j$ be the uniform
distribution, extended by trailing zeros as needed. For each integer
$k\geq1$, we define the map $\mathbf c_k:[0,1]\to\Delta_{k+1}$ and
compute the entropy of the canonical distribution $\mathbf c_k(u)$ as follows.
\begin{align}
\mathbf c_k(u)
  &=u\mathbf u_k+(1-u)\mathbf u_{k+1},
\label{eq:canonical-vector}\\
\mathsf H(\mathbf c_k(u))
  &=h_2\!\left(\frac{1-u}{k+1}\right)
    +\frac{k+u}{k+1}\log k.
\label{eq:canonical-entropy-explicit}
\end{align}
Indeed, $\mathbf c_k(u)$ has $k$ coordinates equal to
$\tfrac{k+u}{k(k+1)}$ and one coordinate equal to $\tfrac{1-u}{k+1}$.
Its entropy is continuous in $u$ and strictly decreases from
$\log(k+1)$ to $\log k$ as $u$ increases from $0$ to $1$.
In particular, every entropy value $\mathsf H(\mathbf c_k(u))$ in
$[\log k,\log(k+1)]$ determines a unique parameter $u\in[0,1]$.
\begin{theorem}[Canonical minimizers of surrogate entropy]
\label{thm:sharp-surrogate}
Let $\mathbf p\in\Delta_m$ and
$\mathbf q\in\Delta_n$, where $m\leq n$, and let $\mathsf T(\mathbf p,\mathbf q)$
be the surrogate distribution of Definition~\ref{def:surrogate-vector}.
Suppose that, for some integer $k\geq1$, $\mathsf H(\mathbf p),\mathsf H(\mathbf q)\in(\log k,\log(k+1))$.
Choose $u,v\in(0,1)$ to match the two input entropies.
These parameters are unique, and we have
\begin{gather}
\mathsf H(\mathbf p)=\mathsf H(\mathbf c_k(u)),\qquad
\mathsf H(\mathbf q)=\mathsf H(\mathbf c_k(v)),\label{eq:input-parameters}\\
\mathsf H\bigl(\mathsf T(\mathbf p,\mathbf q)\bigr)
\geq \mathsf H(\mathbf c_k(uv)),
\label{eq:sharp-surrogate}
\end{gather}
with equality in \eqref{eq:sharp-surrogate} if and only if
$\mathbf p=\mathbf c_k(u)$ and $\mathbf q=\mathbf c_k(v)$,
up to zero padding.
\end{theorem}
The proof is given at the end of this section.
We first introduce layer coordinates, in which the surrogate
operation becomes multiplication.
We then take a cumulative layer power of each input distribution.
A convex combination of the resulting entropies gives
a lower bound on the surrogate entropy.
Next, we show that canonical distributions minimize
entropy production among distributions with the same entropy. This implies that, for every $\tau\geq1$, they also minimize
the entropy after taking the cumulative layer power $\tau$.
Combining this result with the first lower bound proves the theorem.

\subsection{Layer Coordinates and Cumulative Layer Powers}
By Definition~\ref{def:surrogate-vector},
appending $n-m$ zeros to $\mathbf p$ does not change the surrogate distribution:
\begin{align}
\mathsf T\bigl((\mathbf p,\mathbf0_{n-m}),\mathbf q\bigr)
=\mathsf T(\mathbf p,\mathbf q).
\label{eq:surrogate-padding}
\end{align}
Therefore, we may take both input distributions to have the same length
in the following analysis.

By Shannon's rectangular decomposition~\cite{Shannon1951},
every non-increasing probability vector $\mathbf p\in\Delta_n$
can be uniquely written as a convex combination of
$\mathbf u_1,\ldots,\mathbf u_n$.
\[
\mathbf p=\sum_{j=1}^{n}\alpha_j(\mathbf p)\mathbf u_j,
\qquad
\alpha_j(\mathbf p)=j(p_j-p_{j+1}),\qquad 1\leq j\leq n,
\]
where $p_{n+1}=0$. We call $\alpha_j(\mathbf p)$ the $j$th layer mass of
$\mathbf p$. The layer masses are nonnegative and sum to one.
For $0\leq j\leq n$, define the cumulative layer coordinates
$F_j:\Delta_n\to[0,1]$ by $F_0(\mathbf p)=0$ and
\begin{equation}
F_j(\mathbf p)
=\sum_{i=1}^{j}\alpha_i(\mathbf p)
=\sum_{i=1}^{j}p_i-jp_{j+1},
\qquad 1\leq j\leq n.
\label{eq:layer-cumulative}
\end{equation}
Since
$\alpha_j(\mathbf p)=F_j(\mathbf p)-F_{j-1}(\mathbf p)$,
these coordinates uniquely determine $\mathbf p$. The reconstruction
formula and the ordering of the coordinates are
\begin{gather}
\mathbf p=\sum_{j=1}^{n}
\bigl(F_j(\mathbf p)-F_{j-1}(\mathbf p)\bigr)\mathbf u_j,
\label{eq:F-decomposition}\\
0=F_0(\mathbf p)\leq F_1(\mathbf p)\leq\cdots\leq F_n(\mathbf p)=1.
\end{gather}
For $\mathbf p,\mathbf q\in\Delta_n$, recall the partial sums $P_j=\sum_{i=1}^j p_i$
and $Q_j=\sum_{i=1}^j q_i$ from Definition~\ref{def:surrogate-vector}.
By \eqref{eq:layer-cumulative},
$F_j(\mathbf p)=P_j-jp_{j+1}$ and $F_j(\mathbf q)=Q_j-jq_{j+1}$.

\Needspace{22\baselineskip}
\begin{lemma}[Multiplication of cumulative layer coordinates]
\label{lem:layer-product}
For $\mathbf p,\mathbf q\in\Delta_n$,
\begin{align}
F_j\bigl(\mathsf T(\mathbf p,\mathbf q)\bigr)
=F_j(\mathbf p)F_j(\mathbf q),\qquad 1\leq j\leq n.
\label{eq:layer-product}
\end{align}
\end{lemma}
\input{replacements/lemma16.tex}

\begin{remark}
The uniform distributions form a closed family under the surrogate
operation. For $1\leq i,j\leq n$, regard $\mathbf u_i$ and $\mathbf u_j$
as vectors in $\Delta_n$ by appending zeros. Since
$F_k(\mathbf u_i)=0$ for $k<i$ and $F_k(\mathbf u_i)=1$ for $k\geq i$,
the above lemma implies
\[
\mathsf T(\mathbf u_i,\mathbf u_j)=\mathbf u_{\max\{i,j\}}.
\]
\end{remark}
\Needspace{12\baselineskip}
For $1\leq j<n$, write $\mathbf b_j=\mathbf u_j-\mathbf u_{j+1}\in\mathbb R^n$.

\begin{lemma}[Comparison in layer coordinates]
\label{lem:layer-majorization}
If $\mathbf r,\mathbf s\in\Delta_n$ satisfy
$F_j(\mathbf r)\leq F_j(\mathbf s)$ for every $j<n$, then
$\mathbf r\preceq\mathbf s$.
\end{lemma}
\begin{proof}
For any $\mathbf p\in\Delta_n$, summation by parts in
\eqref{eq:F-decomposition} gives
\begin{align}
\mathbf p
&=\mathbf u_n+\sum_{j=1}^{n-1}F_j(\mathbf p)\mathbf b_j,
\label{eq:layer-affine}\\
\sum_{i=1}^{\ell}p_i
&=\frac{\ell}{n}
+\sum_{j=\ell}^{n-1}\frac{\ell F_j(\mathbf p)}{j(j+1)},
\qquad 1\leq\ell\leq n.
\label{eq:layer-prefix}
\end{align}
All coefficients in the last sum are nonnegative. $F_j(\mathbf r)\leq F_j(\mathbf s)$ implies $\sum_{i=1}^{\ell}r_i\leq\sum_{i=1}^{\ell}s_i$,  proving the assertion.
\end{proof}

\Needspace{13\baselineskip}
\begin{corollary}[Majorization property of the surrogate distribution]
\label{double}
Let $\mathbf p\in\Delta_m$ and
$\mathbf q\in\Delta_n$, where $m\leq n$.
After extending $\mathbf p$ to length $n$ by zeros, we have the majorization
relations and the resulting entropy bound
\begin{gather}
\mathsf T(\mathbf p,\mathbf q)\preceq\mathbf p,\qquad
\mathsf T(\mathbf p,\mathbf q)\preceq\mathbf q,\\
\mathsf H\bigl(\mathsf T(\mathbf p,\mathbf q)\bigr)
\geq\max\{\mathsf H(\mathbf p),\mathsf H(\mathbf q)\}.
\end{gather}
\end{corollary}

\begin{proof}
By \eqref{eq:surrogate-padding}, we may append zeros to
$\mathbf p$ and work with both inputs in $\Delta_n$.
Since $0\leq F_j(\mathbf p),F_j(\mathbf q)\leq1$,
Lemma~\ref{lem:layer-product} gives
\begin{align}
F_j\bigl(\mathsf T(\mathbf p,\mathbf q)\bigr)=F_j(\mathbf p)F_j(\mathbf q) \nonumber
\leq\min\{F_j(\mathbf p),F_j(\mathbf q)\},
\qquad 1\leq j<n.
\end{align}
Both majorization relations follow from
Lemma~\ref{lem:layer-majorization}.
The entropy inequality then follows from Schur concavity.
\end{proof}

\begin{definition}[Cumulative layer power]
\label{def:cumulative-layer-power}
For $\mathbf p\in\Delta_n$ and $\tau>0$, we define
the cumulative layer power $\mathbf p^{[\tau]}$ as the unique vector in $\Delta_n$ whose
cumulative layer coordinates satisfy
$F_j(\mathbf p^{[\tau]})=F_j(\mathbf p)^\tau$ for $0\leq j\leq n$.
By \eqref{eq:F-decomposition}, this gives
\begin{equation}
\mathbf p^{[\tau]}=\sum_{j=1}^{n}
\bigl(F_j(\mathbf p)^\tau-F_{j-1}(\mathbf p)^\tau\bigr)\mathbf u_j.
\label{eq:cumulative-layer-definition}
\end{equation}
Here $0^\tau=0$. Since
$0=F_0(\mathbf p)^\tau\leq F_1(\mathbf p)^\tau\leq\cdots\leq F_n(\mathbf p)^\tau=1$,
the coefficients of $\mathbf p^{[\tau]}$ are nonnegative and sum to one.
Since each $\mathbf u_j$ is a non-increasing probability vector,
\eqref{eq:cumulative-layer-definition} expresses $\mathbf p^{[\tau]}$
as a convex combination of such vectors.
Therefore, $\mathbf p^{[\tau]}\in\Delta_n$.
\end{definition}

\begin{remark}
For $\mathbf p\in\Delta_n$, $s,t,\tau>0$, any integer $k\geq1$ and
$u\in[0,1]$, the cumulative layer power satisfies the following
identities and preserves the family of canonical distributions.
\begin{align}
(\mathbf p^{[s]})^{[t]}&=\mathbf p^{[st]},\qquad
\mathsf T(\mathbf p^{[s]},\mathbf p^{[t]})=\mathbf p^{[s+t]},
\label{eq:cumulative-layer-identities}\\
\mathbf c_k(u)^{[\tau]}&=\mathbf c_k(u^\tau).
\end{align}
\end{remark}

\Needspace{15\baselineskip}
The following lemma shows that the entropy of the surrogate distribution
admits a lower bound in terms of cumulative layer powers of the input
distributions.
\begin{lemma}[Cumulative layer mixture inequality]
\label{lem:cumulative-layer-mixture}
For $\mathbf p,\mathbf q\in\Delta_n$ and $0<\lambda<1$,
\begin{align}
\mathsf H\bigl(\mathsf T(\mathbf p,\mathbf q)\bigr)
\geq\lambda \mathsf H(\mathbf p^{[1/\lambda]})
+(1-\lambda)\mathsf H(\mathbf q^{[1/(1-\lambda)]}).
\label{eq:cumulative-layer-mixture}
\end{align}
\end{lemma}
\begin{proof}
Set
$\mathbf r=\lambda\mathbf p^{[1/\lambda]}
+(1-\lambda)\mathbf q^{[1/(1-\lambda)]}\in\Delta_n$.
Lemma~\ref{lem:layer-product} and the weighted AM--GM inequality
give the comparison of cumulative layer coordinates below for $1\leq j<n$.
Lemma~\ref{lem:layer-majorization}, Schur concavity, and entropy
concavity then give the entropy bound.
\begin{align}
F_j\bigl(\mathsf T(\mathbf p,\mathbf q)\bigr)
&=F_j(\mathbf p)F_j(\mathbf q)
\leq\lambda F_j(\mathbf p)^{1/\lambda}
+(1-\lambda)F_j(\mathbf q)^{1/(1-\lambda)}
=F_j(\mathbf r),\\[2pt]
\mathsf H\bigl(\mathsf T(\mathbf p,\mathbf q)\bigr)
&\geq \mathsf H(\mathbf r)
\geq\lambda \mathsf H(\mathbf p^{[1/\lambda]})
+(1-\lambda)\mathsf H(\mathbf q^{[1/(1-\lambda)]}).
\end{align}
\end{proof}
\Needspace{13\baselineskip}
\subsection{Entropy Production and Support Reduction}
With entropy measured in bits, define the entropy production
$\mathsf J:\Delta_n\to\mathbb R$ by
\begin{align}
\mathsf J(\mathbf p)
=\left.\frac{\mathrm{d}}{\mathrm{d}\tau}\mathsf H(\mathbf p^{[\tau]})\right|_{\tau=1}.
\label{eq:production-definition}
\end{align}
Let $d$ be the number of positive entries of $\mathbf p$. Since
$F_j(\mathbf p)=1$ for $d\leq j\leq n$, \eqref{eq:cumulative-layer-definition}
preserves the trailing zeros, which we now delete. If $d=1$, then
$\mathsf J(\mathbf p)=0$. For $d\geq2$, apply \eqref{eq:layer-affine}
to $\mathbf p^{[\tau]}$ and differentiate its entropy at $\tau=1$.
Since its entries sum to one, we obtain
\begin{align}
\mathbf p^{[\tau]}
&=\mathbf u_d+\sum_{j=1}^{d-1}F_j(\mathbf p)^\tau\mathbf b_j,\\
\mathsf J(\mathbf p)
&=-\sum_{j=1}^{d-1}F_j(\mathbf p)\ln F_j(\mathbf p)
  \langle\mathbf b_j,\log\mathbf p\rangle \nonumber\\
&=(\ln2)\sum_{j=1}^{d-1}[-F_j(\mathbf p)\log F_j(\mathbf p)]
  \langle\mathbf b_j,\log\mathbf p\rangle,
\label{eq:production-formula}
\end{align}
where $0\ln0=0\log0=0$, $\log\mathbf p\in\mathbb R^d$ is taken componentwise,
and $\langle\cdot,\cdot\rangle$ is the usual inner product on $\mathbb R^d$.
For $1\leq j<d$, the ordering of the coordinates gives
\begin{align}
\langle\mathbf b_j,\log\mathbf p\rangle
=\frac{\sum_{i=1}^j\log p_i-j\log p_{j+1}}{j(j+1)}\geq0.
\end{align}
By the definition of $\mathsf J$,
\eqref{eq:cumulative-layer-identities}, and the chain rule,
\begin{align}
\mathsf J(\mathbf p^{[\tau]})
&=
\left.
\frac{\mathrm{d}}{\mathrm{d}s}
\mathsf H\bigl((\mathbf p^{[\tau]})^{[s]}\bigr)
\right|_{s=1}=
\left.
\frac{\mathrm{d}}{\mathrm{d}s}
\mathsf H(\mathbf p^{[\tau s]})
\right|_{s=1}
\nonumber\\
&=
\tau\frac{\mathrm{d}}{\mathrm{d}\tau}\mathsf H(\mathbf p^{[\tau]}),
\qquad \tau>0.
\label{eq:production-semigroup}
\end{align}
In particular, $\mathsf H(\mathbf p^{[\tau]})$ is nondecreasing in $\tau$. 

\Needspace{18\baselineskip}
The following two lemmas establish the minimum-production
property of the canonical distribution.
The first treats a fixed alphabet, while the second reduces
larger supports without changing the entropy.

\begin{lemma}[Minimum production on a fixed alphabet]
\label{prop:base-production}
Let $n\geq2$, $0<u<1$, and $\mathbf p\in\Delta_n$ satisfy
$\mathsf H(\mathbf p)=\mathsf H(\mathbf c_{n-1}(u))$.
Then
\begin{align}
\mathsf J(\mathbf p)\geq\mathsf J(\mathbf c_{n-1}(u)),
\label{eq:base-production}
\end{align}
with equality if and only if $\mathbf p=\mathbf c_{n-1}(u)$.
\end{lemma}
\begin{proof}
See Appendix~\ref{app:base-production}.
\end{proof}

\begin{lemma}[Support reduction at fixed entropy]
\label{prop:support-reduction}
Let $n\geq3$ and let $\mathbf p\in\Delta_n$ have positive
coordinates. If $\mathsf H(\mathbf p)<\log(n-1)$, then there exists
$\mathbf q\in\Delta_{n-1}$ with positive coordinates such that
\begin{align}
\mathsf H(\mathbf q)=\mathsf H(\mathbf p),
\qquad
\mathsf J(\mathbf q)<\mathsf J(\mathbf p).
\label{eq:support-reduction}
\end{align}
\end{lemma}
\begin{proof}
See Appendix~\ref{app:support-reduction}.
\end{proof}

\Needspace{18\baselineskip}
The following corollary shows that, among distributions with the
same initial entropy, the path starting from the canonical
distribution has the smallest entropy at every $\tau\geq1$.

\begin{corollary}[Minimum production and entropy comparison under cumulative layer powers]
\label{cor:cumulative-layer-comparison}
Let $k\geq1$ be an integer, $0<u<1$, and $\mathbf p\in\Delta_n$
for some $n\geq1$. Suppose $\mathsf H(\mathbf p)=\mathsf H(\mathbf c_k(u))$.
Then
\begin{align}
\mathsf J(\mathbf p)&\geq\mathsf J(\mathbf c_k(u)),
\label{eq:sharp-production}\\
\mathsf H(\mathbf p^{[\tau]})
&\geq \mathsf H(\mathbf c_k(u^\tau)),\qquad\tau\geq1.
\label{eq:sharp-cumulative-layer}
\end{align}
Equality in \eqref{eq:sharp-production}, or in
\eqref{eq:sharp-cumulative-layer} for any $\tau>1$, holds if and only if
$\mathbf p=\mathbf c_k(u)$, up to zero padding.
\end{corollary}
\begin{proof}
First, we prove \eqref{eq:sharp-production}.
Let $d$ be the number of positive entries of $\mathbf p$ and delete the trailing zeros.
Since $0<u<1$, the entropy constraint gives
$\log k<\mathsf H(\mathbf p)<\log(k+1)$, and hence $d\geq k+1$. If $d>k+1$, then
\begin{align}
\mathsf H(\mathbf p)<\log(k+1)\leq\log(d-1).
\end{align}
Lemma~\ref{prop:support-reduction} therefore reduces the support
by one while preserving entropy and strictly decreasing production.
Applying it repeatedly gives $\widetilde{\mathbf p}\in\Delta_{k+1}$
with the same entropy. If $d=k+1$, take
$\widetilde{\mathbf p}=\mathbf p$. Lemma~\ref{prop:base-production}
now gives
\begin{align}
\mathsf J(\mathbf p)
\geq\mathsf J(\widetilde{\mathbf p})
\geq\mathsf J(\mathbf c_k(u)).
\end{align}
The first inequality is strict when $d>k+1$. When $d=k+1$, equality is
characterized by Lemma~\ref{prop:base-production}. This proves
\eqref{eq:sharp-production} and its equality statement.

We next prove \eqref{eq:sharp-cumulative-layer}.
If $\mathbf p=\mathbf c_k(u)$ up to zero padding, then
$\mathbf p^{[\tau]}=\mathbf c_k(u^\tau)$ for every $\tau\geq1$,
so equality holds throughout.

Now suppose that $\mathbf p\neq\mathbf c_k(u)$, even after zero padding,
and define $D:[1,\infty)\to\mathbb R$ by
\begin{align*}
D(\tau)
=\mathsf H(\mathbf p^{[\tau]})
-\mathsf H(\mathbf c_k(u^\tau)),
\qquad \tau\geq1.
\end{align*}
The function $D$ is continuously differentiable and satisfies
$D(1)=0$.
We will show that $D(\tau)>0$ for every $\tau>1$.

First, we claim that $D'(\tau)>0$ whenever $D(\tau)=0$.
Indeed, at such a point, $\mathbf p^{[\tau]}$ and
$\mathbf c_k(u^\tau)$ have the same entropy.
If these distributions coincided up to zero padding, applying the cumulative layer power $1/\tau$ to both sides
would give $\mathbf p=\mathbf c_k(u)$ up to zero padding,
contrary to our assumption.
Thus \eqref{eq:sharp-production} and its equality condition give
$\mathsf J(\mathbf p^{[\tau]})>\mathsf J(\mathbf c_k(u^\tau))$.
Together with \eqref{eq:production-semigroup} and
$\mathbf c_k(u)^{[\tau]}=\mathbf c_k(u^\tau)$, this yields
\begin{align*}
D'(\tau)
=\frac{
\mathsf J(\mathbf p^{[\tau]})
-\mathsf J(\mathbf c_k(u^\tau))
}{\tau}
>0,
\end{align*}
proving the claim.

In particular, $D'(1)>0$, so $D(\tau)>0$ on some interval
$(1,1+\varepsilon)$.
If $D(\tau)\leq0$ for some $\tau>1$, continuity would give
a first zero $\tau_0>1$, with $D(\tau)>0$ for
$1<\tau<\tau_0$.
Hence $D'(\tau_0)\leq0$, contradicting $D'(\tau_0)>0$.
Thus $D(\tau)>0$ for every $\tau>1$, proving
\eqref{eq:sharp-cumulative-layer} and its equality condition.
\end{proof}

\subsection{Proof of the Sharp Entropy Bound}
We now use these results to prove the theorem.
\input{replacements/theorem15.tex}

%% file: replacements/lemma16.tex
\begin{proof}
Write $\mathbf w^*=\mathsf T(\mathbf p,\mathbf q)$ and abbreviate
$W_j^*=W_{\mathbf p,\mathbf q}^*(j)=\sum_{i=1}^j w_i^*$.
For $j<n$, the definition of the surrogate gives
\begin{align}
 F_j(\mathbf w^*)
 &= W_j^*-jw_{j+1}^*
  = W_j^*-j(W_{j+1}^*-W_j^*)
  = (j+1)W_j^*-jW_{j+1}^* \notag\\
 &= (j+1)\biggl(P_jQ_j+j\sum_{i=j+1}^n p_iq_i\biggr)
   -j\biggl(P_{j+1}Q_{j+1}+(j+1)\sum_{i=j+2}^n p_iq_i\biggr)\notag\\
 &= (j+1)P_jQ_j-jP_{j+1}Q_{j+1}+j(j+1)p_{j+1}q_{j+1}
 \label{eq:surrogate-cancellation}\\
 &= P_jQ_j-j(P_jq_{j+1}+p_{j+1}Q_j)+j^2p_{j+1}q_{j+1}\notag\\
 &= (P_j-jp_{j+1})(Q_j-jq_{j+1})=F_j(\mathbf p)F_j(\mathbf q).
 \label{eq:product-cdf}
\end{align}
At $j=n$, both sides are one.
\end{proof}

%% file: replacements/theorem15.tex
\begin{proof}[Proof of Theorem~\ref{thm:sharp-surrogate}]
By \eqref{eq:surrogate-padding}, we may take $m=n$. For $u,v$ as in
\eqref{eq:input-parameters}, choose the weight in
Lemma~\ref{lem:cumulative-layer-mixture} so that the two powers give the
same canonical parameter. With $\lambda=\log u/\log(uv)$, we have
$0<\lambda<1$ and $u^{1/\lambda}=v^{1/(1-\lambda)}=uv$.
Hence, by Lemma~\ref{lem:cumulative-layer-mixture} and
Corollary~\ref{cor:cumulative-layer-comparison},
\begin{align}
 \mathsf H\bigl(\mathsf T(\mathbf p,\mathbf q)\bigr)
 &\ge \lambda\mathsf H(\mathbf p^{[1/\lambda]})
          +(1-\lambda)\mathsf H(\mathbf q^{[1/(1-\lambda)]})\notag\\
 &\ge \mathsf H(\mathbf c_k(uv)).
 \label{eq:sharp-surrogate-chain}
\end{align}
Both exponents in \eqref{eq:sharp-surrogate-chain} exceed one. Hence, by
\eqref{eq:sharp-cumulative-layer},
equality in the second inequality holds only if
$\mathbf p=\mathbf c_k(u)$ and $\mathbf q=\mathbf c_k(v)$ up to zero padding.
Conversely, for these inputs Lemma~\ref{lem:layer-product} gives
\begin{equation}
 \mathsf T(\mathbf c_k(u),\mathbf c_k(v))=\mathbf c_k(uv),
 \label{eq:canonical-product}
\end{equation}
so equality holds throughout.
\end{proof}

%% file: parts/bound.tex
\Needspace{38\baselineskip}
\section{Entropy Bounds on the Three-Dimensional Face}
\label{sec:face-characterization}
We now apply the surrogate inequality to the original entropy problem.

\begin{theorem}[Entropy bound for coordinatewise injective functions]
\label{thm:output-entropy-bound}
Let $X$ and $Y$ be independent finite-valued random variables, and let
$\mathsf f:\operatorname{supp}(X)\times\operatorname{supp}(Y)\to\mathcal Z$
be coordinatewise injective, where $\mathcal Z$ is finite.
Write $x=\mathsf H(X)$ and $y=\mathsf H(Y)$. For each integer $k\ge1$
and $0\le t\le1$, recall that $\mathbf c_k(t)=t\mathbf u_k+(1-t)\mathbf u_{k+1}$,
where $\mathbf u_j$ is uniform on the first $j$ of the $k+1$ points
for $j=k,k+1$.
Then
\begin{equation}
 \mathsf H(\mathsf f(X,Y))\ge
 \begin{cases}
  \mathsf H(\mathbf c_k(uv)), &
     \text{if }x,y\in(\log k,\log(k+1))\text{ for some integer } k\ge1,\\
  \max\{x,y\}, & \text{otherwise},
 \end{cases}
 \label{eq:output-entropy-bound}
\end{equation}
where in the first case $u,v\in(0,1)$ are uniquely determined by
$\mathsf H(\mathbf c_k(u))=x$ and $\mathsf H(\mathbf c_k(v))=y$.
\end{theorem}

\begin{proof}
After relabelling and, if necessary, interchanging the inputs, let
$\mathbf p\in\Delta_m$ and $\mathbf q\in\Delta_n$ be their ordered
distributions, with $m\le n$. Lemma~\ref{sug1} and Corollary~\ref{double} give
\begin{equation}
 \mathsf H(\mathsf f(X,Y))\ge \mathsf H\bigl(\mathsf T(\mathbf p,\mathbf q)\bigr)
 \ge\max\{x,y\}.
 \label{eq:elementary-output}
\end{equation}
When both input entropies lie in the $k$th open strip,
Theorem~\ref{thm:sharp-surrogate} strengthens the last bound
in \eqref{eq:elementary-output} from $\max\{x,y\}$ to
$\mathsf H(\mathbf c_k(uv))$.
\end{proof}

\pdfbookmark[2]{Optimality of Binary XOR}{xor.minimum}
For $k=1$, the lower bound in~\eqref{eq:output-entropy-bound} coincides
with Mrs.~Gerber's function~\cite{joganantharam2014}. For $p,q\in[0,1]$,
write $p\star q=p(1-q)+(1-p)q$ for binary convolution.
Recall that $h_2^{-1}$ takes values in $[0,1/2]$.

\begin{theorem}[Optimality of binary XOR]
\label{thm:gerber}
For every $x,y\in[0,1]$,
\[
 \min_{X,Y,\mathsf f}\mathsf H(\mathsf f(X,Y))
 =h_2\bigl(h_2^{-1}(x)\star h_2^{-1}(y)\bigr),
\]
where the minimum is over all independent finite-valued $X,Y$ with
$\mathsf H(X)=x$, $\mathsf H(Y)=y$, and all coordinatewise injective
functions $\mathsf f$ on $\operatorname{supp}(X)\times\operatorname{supp}(Y)$
with arbitrary finite output alphabets. Binary XOR (addition modulo two,
denoted by $\oplus$) attains the minimum.
\end{theorem}
\begin{proof}
Put $p=h_2^{-1}(x)$ and $q=h_2^{-1}(y)$. Since
$\mathbf c_1(1-2p)=(1-p,p)$ and $1-2(p\star q)=(1-2p)(1-2q)$,
Theorem~\ref{thm:output-entropy-bound} gives the lower bound $h_2(p\star q)$
for $0<x,y<1$. On the boundary, at least one of $p,q$ belongs to
$\{0,1/2\}$, so $h_2(p\star q)=\max\{x,y\}$. For independent
$X\sim\mathrm{Bern}(p)$ and $Y\sim\mathrm{Bern}(q)$, we have
$\Pr(X\oplus Y=1)=p\star q$, giving equality.
\end{proof}

For $(a_1,a_2,b)\in F$, put $x=a_1+b$ and $y=a_2+b$. If $x,y$ do not lie
in a common open strip, every such vector is entropic by~\eqref{eq:initial-inner}.
Taking $b=\min\{x,y\}$ gives $a_1+a_2+b=x+y-b=\max\{x,y\}$.
Proposition~\ref{prop:face-representation} and~\eqref{eq:elementary-output}
then give equality for both the output and surrogate entropies.

Otherwise, let $k,u,v$ be as in~\eqref{eq:output-entropy-bound} and put
$z=\mathsf H(\mathbf c_k(uv))$. Every entropic vector satisfies
$a_1+a_2+b\ge z$. The equality surface of this outer bound is given by
\[
 (a_1,a_2,b)=(z-y,z-x,x+y-z).
\]
On the symmetric section $a_1=a_2=a$, we have $v=u$, so
$a=z-x$ and $b=2x-z$, where $x=\mathsf H(\mathbf c_k(u))$ and
$z=\mathsf H(\mathbf c_k(u^2))$ for $0\le u\le1$.

\Needspace{22\baselineskip}
\begin{theorem}[Exact characterization in $\Omega_2$]
\label{thm:face-characterization}
Let $(a_1,a_2,b)\in\Omega_2$, that is, $a_1,a_2\ge0$, $0<b<1$,
$a_1+b<1$ and $a_2+b<1$. With $\mathbf c_1(t)=((1+t)/2,(1-t)/2)$
for $0\le t\le1$, let $u,v\in(0,1)$ be determined by
$\mathsf H(\mathbf c_1(u))=a_1+b$ and $\mathsf H(\mathbf c_1(v))=a_2+b$.
Then $(a_1,a_2,b)$ is entropic if and only if
\[
 a_1+a_2+b\ge \mathsf H(\mathbf c_1(uv)).
\]
\end{theorem}

%% file: parts/face.tex
\begin{proof}
Necessity follows from Proposition~\ref{prop:face-representation}
and Theorem~\ref{thm:output-entropy-bound} with $k=1$.
To prove sufficiency, let $u_t,v_t\in(0,1)$ be determined for each $t\in[0,1]$ by
\[
 \mathsf H(\mathbf c_1(u_t))=b+ta_1,\qquad
 \mathsf H(\mathbf c_1(v_t))=b+ta_2.
\]
The parameters $u_t$ and $v_t$ are unique and depend continuously on $t$.
Define $g:[0,1]\to\mathbb R$ by
$g(t)=b+t(a_1+a_2)-\mathsf H(\mathbf c_1(u_t v_t))$.
Since $u_1=u$ and $v_1=v$, the hypothesis gives $g(1)\geq0$.
Let $w\in(0,1)$ be the unique parameter satisfying
$\mathsf H(\mathbf c_1(w))=b$. Then $u_0=v_0=w$, and
$g(0)=\mathsf H(\mathbf c_1(w))-\mathsf H(\mathbf c_1(w^2))<0$,
since $u\mapsto \mathsf H(\mathbf c_1(u))$ is strictly decreasing.
Continuity therefore gives $t_0\in(0,1]$ with $g(t_0)=0$.

\Needspace{7\baselineskip}
Choose independent binary random variables $X$ and $Y$ with distributions
$\mathbf c_1(u_{t_0})$ and $\mathbf c_1(v_{t_0})$. Their XOR has distribution
$\mathbf c_1(u_{t_0}v_{t_0})$. The entropy function of $(X,Y,X\oplus Y)$
therefore has coordinates $(t_0a_1,t_0a_2,b)$. The required vector is obtained by adding
\[
 (1-t_0)a_1\mathbf r_{U^{13}_{1,2}}+(1-t_0)a_2\mathbf r_{U^{23}_{1,2}}.
\]
Every nonnegative multiple of either rank function is entropic.
The result then follows from Lemma~\ref{lem:sum-entropic}.
\end{proof}

\begin{proposition}[Nonattainment in higher entropy strips]
\label{prop:high-strip-nonattainment}
Under the assumptions of Theorem~\ref{thm:output-entropy-bound}, if
$\mathsf H(X),\mathsf H(Y)\in(\log k,\log(k+1))$ for some integer $k\geq2$,
then, with $u,v$ as in \eqref{eq:output-entropy-bound},
\[
 \mathsf H(\mathsf f(X,Y))>\mathsf H(\mathbf c_k(uv)).
\]
\end{proposition}
\begin{proof}
Suppose equality holds. By Theorem~\ref{thm:sharp-surrogate},
the ordered input distributions must be
$\mathbf p=\mathbf c_k(u)$ and $\mathbf q=\mathbf c_k(v)$,
up to zero padding.
Moreover, strict Schur concavity in the proof of
Lemma~\ref{sug1} gives $\mathsf S(\mathbf p,\mathbf q)=\mathsf T(\mathbf p,\mathbf q)$
after zero padding to a common length, and hence
$W_{\mathbf p,\mathbf q}(2)=W^*_{\mathbf p,\mathbf q}(2)$.

Write $\mathbf p=(A,\ldots,A,B)$ and
$\mathbf q=(C,\ldots,C,D)$, with $k$ copies of $A$ and $C$,
where $A>B>0$ and $C>D>0$.
By the rearrangement inequality,
$W_{\mathbf p,\mathbf q}(1)=kAC+BD$,
and every maximizing matching contains the unique cell of
weight $BD$. By Definition~\ref{def:surrogate-vector},
$W^*_{\mathbf p,\mathbf q}(2)=4AC+2((k-2)AC+BD)=2W_{\mathbf p,\mathbf q}(1)$.

Any feasible selection for $W_{\mathbf p,\mathbf q}(2)$
forms a bipartite graph of maximum degree at most two.
Its components are paths and even cycles, so its edges can be
partitioned into two disjoint matchings.
At most one of these matchings contains the cell of weight $BD$,
so at most one has weight $W_{\mathbf p,\mathbf q}(1)$.
This contradicts the assumed equality, since
\[
W_{\mathbf p,\mathbf q}(2)<2W_{\mathbf p,\mathbf q}(1)=W^*_{\mathbf p,\mathbf q}(2).\qedhere
\]
\end{proof}

\subsection{Translation of the Binary-XOR Inner Bound}

\begin{proposition}\label{prop:integer-translation}
If $(a_1,a_2,b)\in\Fface$ is entropic, then
$(a_1,a_2,b+\log m)$ is entropic for every integer $m\geq1$.
\end{proposition}
\begin{proof}
Since $\log m\cdot \mathbf r_{U_{2,3}}$ is entropic for every integer $m\geq1$,
the assertion follows from Lemma~\ref{lem:sum-entropic}.
\end{proof}

By Proposition~\ref{prop:integer-translation}, translating the
binary-XOR inner bound by $\log m$ in the $b$-direction,
for every integer $m\geq1$, gives the translated XOR inner
bound shown in Fig.~\ref{fig:surrogate-outer}.

\Needspace{14\baselineskip}
\subsection{Numerical Illustration}

On the symmetric section $a_1=a_2=a$, the blue curves in
Fig.~\ref{fig:surrogate-outer}(b) give lower bounds on $a$ for fixed $b$.
To see this, fix an integer $k\ge1$ and put $L(u)=\mathsf H(\mathbf c_k(u))$
for $0\le u\le1$. Since $L'$ is negative and strictly decreasing on $(0,1)$,
the derivative of $2L(u)-L(u^2)$ is $2[L'(u)-uL'(u^2)]<0$.
At fixed $b$, decreasing $a$ below the curve therefore increases $u$ in
$a+b=L(u)$ and violates $b\le 2L(u)-L(u^2)$.

Let $X,Y$ be independent and identically distributed on $\mathbb Z_3$
and let $Z=X+Y\pmod3$. List the probabilities in the order $0,1,2$.
For $0\le t\le1$, the input distributions and
the corresponding symmetric face coordinates are
\begin{align}
 \mathbf p=\mathbf q
   &=\left(\frac{1+2t}{3},\frac{1-t}{3},\frac{1-t}{3}\right),
     \label{eq:ternary-distribution}\\
 a&=\mathsf H(Z)-\mathsf H(X),\qquad b=2\mathsf H(X)-\mathsf H(Z).
     \label{eq:mod3-symmetric-curve}
\end{align}
Varying $t$ gives the modulo-three curve in
Figs.~\ref{fig:surrogate-outer} and~\ref{fig:mod3-improvement}.
For $t=1/3$, the input distribution is
\mbox{$\mathbf p=\mathbf q=(5/9,2/9,2/9)$}, and the point marked
in Fig.~\ref{fig:mod3-improvement} has plot coordinates
\begin{align}
 (b,a)\approx(1.30332935,0.13219115).
 \label{eq:mod3-example}
\end{align}

\originalfigure{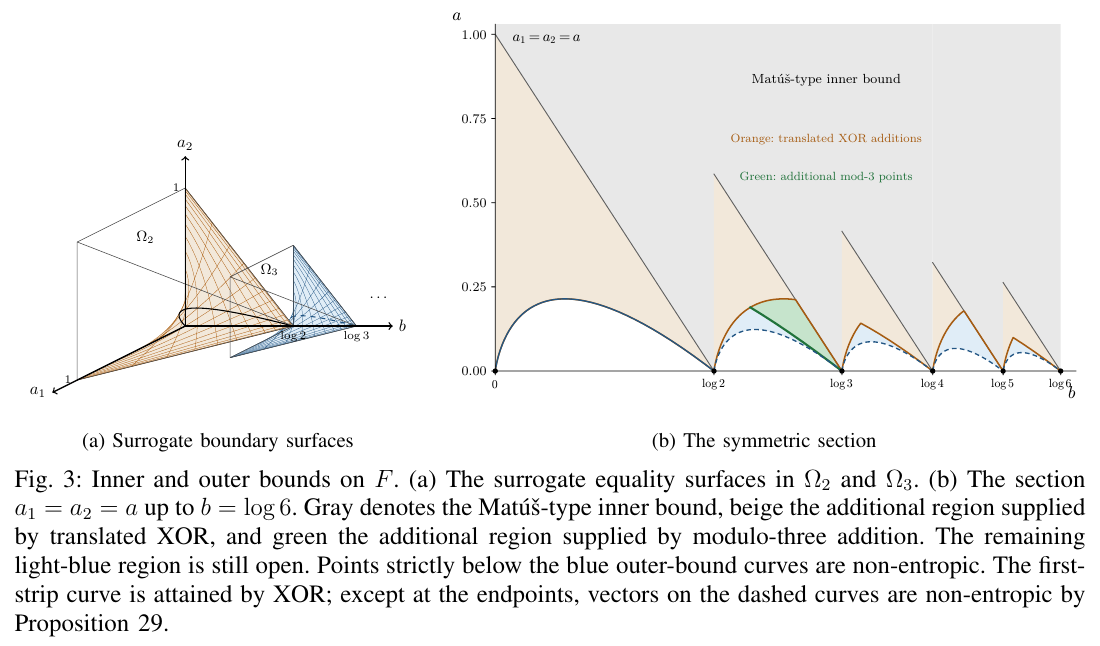}
\originalfigure{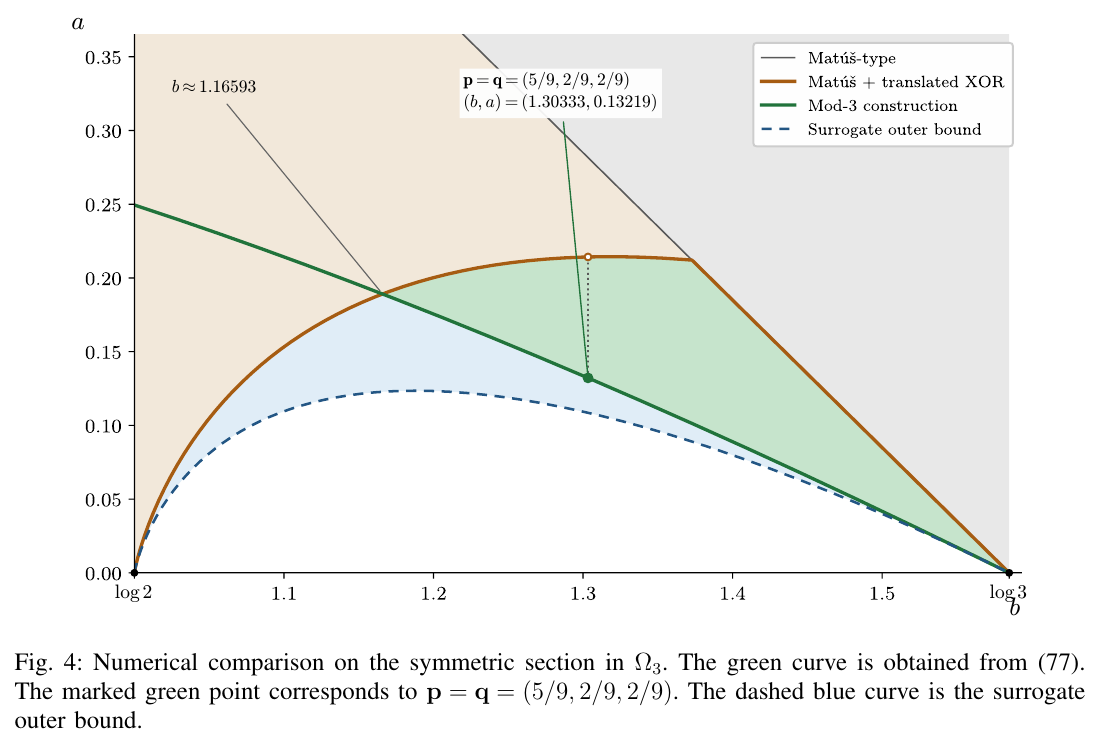}
\FloatBarrier
\subsection{Index Coding and Discrete Entropy Power Inequalities}
\label{subsec:applications}

\begin{remark}[Two-receiver index coding]
A sender observes two independent messages $X$ and $Y$ and broadcasts
$Z=\mathsf f(X,Y)$. One receiver knows $Y$ and requests $X$, and the
other knows $X$ and requests $Y$. Both can decode without error
precisely when $\mathsf H(X\mid Y,Z)=\mathsf H(Y\mid X,Z)=0$.
Equivalently, $\mathsf f$ must be injective in each argument on the
product of the message supports. Theorem~\ref{thm:output-entropy-bound}
therefore bounds the minimum of $\mathsf H(Z)$ over all such encoders.
\end{remark}

\begin{remark}[Discrete entropy power inequalities]
Let $X,Y$ be independent inputs in an abelian group of order $2^n$,
where $n\ge1$ is an integer. Jog and Anantharam~\cite{joganantharam2014}
determined the minimum of $\mathsf H(X+Y)$ for prescribed entropies
$x=\mathsf H(X)$ and $y=\mathsf H(Y)$ in $[0,n]$.
When $x,y\leq1$, binary XOR can
be realized on a subgroup of order two and attains our bound. If
the closed interval between $x$ and $y$ contains an integer, both
formulas give $\max\{x,y\}$. If $x,y\in(j,j+1)$ for some integer
$j\geq1$, their minimum is strictly larger than our bound.
Indeed, when $x,y$ lie in the same strip $(\log k,\log(k+1))$,
this follows from Proposition~\ref{prop:high-strip-nonattainment}
because the group minimum is attained. In the remaining cases our
bound is $\max\{x,y\}$, which is strictly below their formula in the
interior of $(j,j+1)^2$.

For ordinary addition on $\mathbb Z$, let $X$ and $Y$ be independent
with the same finitely supported distribution, and put
$h=\mathsf H(X)=\mathsf H(Y)$. If $h=\mathsf H(\mathbf c_k(u))$ for
an integer $k\ge1$ and $0\leq u\leq1$, Theorem~\ref{thm:output-entropy-bound} gives
\[
  \mathsf H(X+Y)-h \geq \mathsf H(\mathbf c_k(u^2))-h.
\]
For $h\ge0$, let $g(h)$ be the lower bound on the entropy gain given by
Haghighatshoar, Abbe, and Telatar~\cite[Th.~1 and Remark~1]{integer}.
Figure~\ref{fig:integer-epi-iid} compares the two bounds.
At $h=1/2$ bit, our bound gives approximately $0.21354$ bits, while
$g(1/2)\approx0.00419$ bits. At $h=\log k$ for $k\geq2$,
our bound gives zero and $g(h)>0$.
\end{remark}

\originalfigure{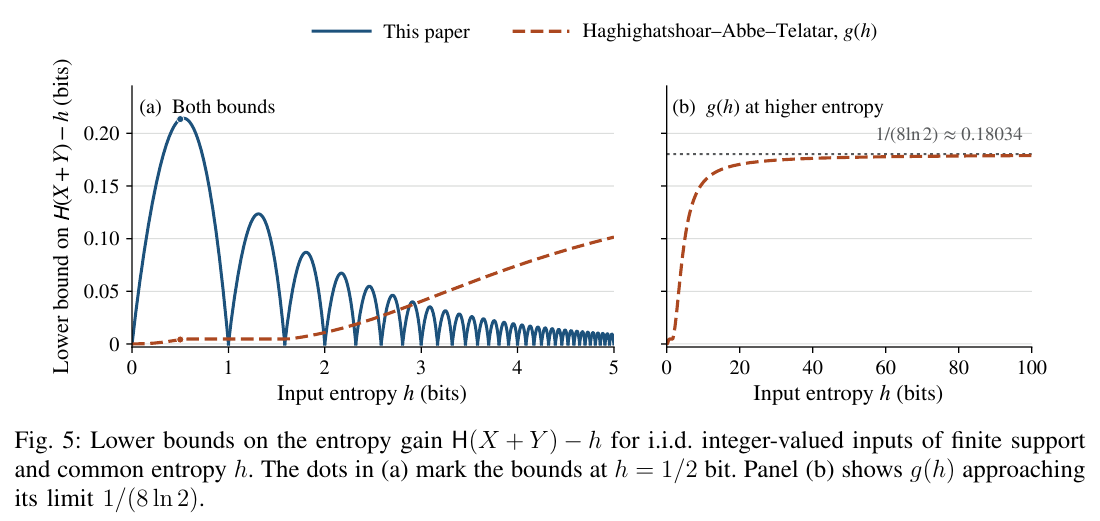}
\FloatBarrier

%% file: parts/conclusion.tex
\section{Conclusion}
\label{sec:conclusion}
We have derived an entropy lower bound for
coordinatewise injective functions and determined the minimum entropy
of the surrogate distribution for arbitrary input entropies. The proof uses multiplication
of cumulative layer coordinates, an entropy comparison under cumulative layer powers, and support
reduction at fixed entropy. For input entropies at most one bit,
binary XOR attains the resulting bound. This gives the exact
entropic region in $\Omega_2$ and, more generally,
on the part of $\Fface$ where both input entropies are at most one.
For the regions $\Omega_k$ with $k\geq3$, the surrogate bound gives an outer
bound. Translations by \(\log m\), for integers \(m\geq1\), extend the binary-XOR inner bound to
higher entropies. Numerical experiments with a one-parameter family
of ternary distributions show a further improvement from modulo-three addition.

%% file: parts/appendices.tex
\appendices

\section{Proof of Lemma~\ref{claim}}
\label{proof:claim}
\begin{proof}
Let $\mathbf p\in\Delta_3$ and $\mathbf q\in\Delta_n$, where $n\ge4$ is
an integer. Recall that $W_{\mathbf p,\mathbf q}(2)$ is the maximum of
$\sum_{i=1}^3\sum_{j=1}^n p_iq_jx_{ij}$ over all binary matrices
$\mathbf X=(x_{ij})$ of size $3\times n$ with row and column sums at most two.
If fewer than six entries are selected, some row contains at most one
selected entry and at most two columns are full, so $n\ge4$ leaves an
available entry in that row. Since all weights are nonnegative, we may
therefore take an optimal $\mathbf X$ with exactly two
ones in each row. For $1\le j\le n$, let $c_j=\sum_{i=1}^3x_{ij}\in\{0,1,2\}$.
Now we show that it is enough to consider an optimal matrix whose column-sum
vector $(c_1,c_2,\ldots,c_n)$ is in non-increasing order.
If $j_1<j_2$ and $c_{j_1}<c_{j_2}$, then there is a row $i$ such that
$x_{i,j_1}=0$ and $x_{i,j_2}=1$. Moving this $1$ from column $j_2$ to column
$j_1$ preserves feasibility. The change of the objective value is
$p_iq_{j_1}-p_iq_{j_2}=p_i(q_{j_1}-q_{j_2})\ge 0$.
Thus this operation does not decrease the objective value. Similarly, if $c_{j_1}=c_{j_2}=1$ with $j_1<j_2$ and their two
$1$'s lie in different rows, moving the latter $1$ to the former
column preserves feasibility and does not decrease the objective.

We repeat these two operations. The process stops after finitely
many steps, since each move shifts a $1$ to an earlier column.
Thus, it suffices to consider optimal matrices satisfying
$c_1\ge c_2\ge \cdots \ge c_n$,
in which all columns of sum $1$ have their $1$ in the same row.

Since each row has at most two $1$'s, there can be at most two columns with
$c_j=1$. Also $\sum_jc_j=6$ and $c_j\in\{0,1,2\}$, so the number of such columns
is even. Therefore the only possible column-sum patterns are
\[
(2,2,2,0,\ldots)
\quad\text{or}\quad
(2,2,1,1,0,\ldots).
\]

In the first case, we choose six entries from the first three columns, or
equivalently delete one entry from each row and each of these three columns.
By the rearrangement inequality, the maximum for this pattern is
\[
\begin{aligned}
W^{(1)}_{\mathbf p,\mathbf q}(2)
&=q_1+q_2+q_3-\min_{\sigma\in\mathfrak S_3}\sum_{i=1}^3p_iq_{\sigma(i)}\\
&=q_1+q_2+q_3-(p_1q_3+p_2q_2+p_3q_1)\\
&=p_1q_1+p_1q_2+p_2q_1+p_2q_3+p_3q_2+p_3q_3,
\end{aligned}
\]
where $\mathfrak S_3$ is the symmetric group on $N_3$.

In the second case, the two columns of sum one have their ones in the same row.
If $t\in\{1,2,3\}$ is the index of this row, the objective value is
$(1-p_t)(q_1+q_2)+p_t(q_3+q_4)$.
Since $q_1+q_2\ge q_3+q_4$, this is maximized when $t=3$. Hence the maximum for this pattern is
\[
W^{(2)}_{\mathbf p,\mathbf q}(2)
=p_1q_1+p_1q_2+p_2q_1+p_2q_2+p_3q_3+p_3q_4.
\]
Taking the maximum over these two patterns gives
$W_{\mathbf p,\mathbf q}(2)
=\max\{W^{(1)}_{\mathbf p,\mathbf q}(2),W^{(2)}_{\mathbf p,\mathbf q}(2)\}$,
as required.
\end{proof}

\Needspace{18\baselineskip}
\section{Proof of Lemma~\ref{prop:base-production}}
\label{app:base-production}
\input{replacements/lemma23.tex}

\Needspace{43\baselineskip}
\section{Proof of Lemma~\ref{prop:support-reduction}}
\label{app:support-reduction}
\input{replacements/lemma24.tex}

%% file: replacements/lemma23.tex
\begin{proof}
Let $n\ge2$, $0<u<1$, and $\mathbf p\in\Delta_n$ satisfy
$\mathsf H(\mathbf p)=\mathsf H(\mathbf c_{n-1}(u))$.
Since $\mathsf H(\mathbf p)>\log(n-1)$, we have $p_n>0$.
We first express $\log n-\mathsf H(\mathbf p)$ as a sum of entropy
increases. Replace the first two entries of $\mathbf p$ by their
average, then the first three by their average, and so on, until
all $n$ entries are equal.

Write $P_m=\sum_{i=1}^m p_i$ for the original partial sums, $1\le m\le n$.
Just before averaging the first $m$ entries, $2\le m\le n$, the first
$m-1$ are all equal to $P_{m-1}/(m-1)$ and the
$m$th is still $p_m$. Dividing these $m$ entries by $P_m$ gives the
canonical distribution
$\mathbf c_{m-1}(t_m)$, where $0\le t_m<1$ and
\[
 \frac{1-t_m}{m}=\frac{p_m}{P_m},\qquad
 t_m=1-\frac{mp_m}{P_m}=\frac{F_{m-1}(\mathbf p)}{P_m}.
\]

For each integer $m\ge2$, define the scaled entropy deficit and production
$f_m,g_m:[0,1)\to[0,\infty)$ by
$f_m(t)=m\bigl(\log m-\mathsf H(\mathbf c_{m-1}(t))\bigr)$ and
$g_m(t)=m\mathsf J(\mathbf c_{m-1}(t))$. By
\eqref{eq:canonical-entropy-explicit} and
$\mathbf c_{m-1}(t)^{[\tau]}=\mathbf c_{m-1}(t^\tau)$,
\begin{equation}
 f_m'(t)=\log\frac{1+t/(m-1)}{1-t},\qquad
 g_m(t)=-t\ln t\, f_m'(t),
 \label{eq:prefix-derivatives}
\end{equation}
where $0\ln0=0$ and $f_m'(0)$ denotes the right derivative.
In particular, $f_m$ is increasing and convex,
and $f_m(0)=g_m(0)=0$.

Averaging the first $m$ entries preserves their total mass $P_m$
and makes their conditional distribution uniform. The increase in entropy is therefore
\[
 P_m\bigl(\log m-\mathsf H(\mathbf c_{m-1}(t_m))\bigr)
 =\frac{P_m}{m}f_m(t_m).
\]
Summing these increases and using the hypothesis, we obtain
\begin{equation}
 \sum_{m=2}^n\frac{P_m}{m}f_m(t_m)
 =\log n-\mathsf H(\mathbf p)=\frac{f_n(u)}n.
 \label{eq:prefix-deficit}
\end{equation}

We next show that the same averaging procedure gives a lower bound
on $\mathsf J(\mathbf p)$. For $\tau\ge1$, let
$P_m(\tau)=\sum_{i=1}^m(\mathbf p^{[\tau]})_i$.
Thus $P_m(1)=P_m$. We claim that $P_m(\tau)\ge P_m^\tau$.
Indeed, by \eqref{eq:layer-prefix},
\begin{align*}
 P_m(\tau)
 &=\frac mn+\sum_{j=m}^{n-1}\frac{m}{j(j+1)}F_j(\mathbf p)^\tau\\
 &\ge\left(\frac mn+\sum_{j=m}^{n-1}\frac{m}{j(j+1)}F_j(\mathbf p)\right)^\tau
 =P_m^\tau,
\end{align*}
where we applied Jensen's inequality since the weights sum to one.

Now $F_{m-1}(\mathbf p^{[\tau]})=(P_m t_m)^\tau$. Applying the
first equality in \eqref{eq:prefix-deficit} to $\mathbf p^{[\tau]}$, we have
\begin{align*}
 \log n-\mathsf H(\mathbf p^{[\tau]})
 &=\sum_{m=2}^n\frac{P_m(\tau)}m
       f_m\left(\frac{P_m^\tau}{P_m(\tau)}t_m^\tau\right)\\
 &\le\sum_{m=2}^n\frac{P_m^\tau}m f_m(t_m^\tau),
\end{align*}
where we used $P_m^\tau/P_m(\tau)\le1$, the convexity of $f_m$
and $f_m(0)=0$. At $\tau=1$ the two sides agree. Hence the right derivative
of the left-hand side, $-\mathsf J(\mathbf p)$, is at most that of the
right-hand side. Using~\eqref{eq:prefix-derivatives} gives
\begin{align}
 \left.\frac{d}{d\tau}\bigl(P_m^\tau f_m(t_m^\tau)\bigr)\right|_{\tau=1}
 &=P_m\bigl[(\ln P_m)f_m(t_m)-g_m(t_m)\bigr],\notag\\[2pt]
 \mathsf J(\mathbf p)&\ge
 \sum_{m=2}^n\frac{P_m}m\left(g_m(t_m)+f_m(t_m)\ln\frac1{P_m}\right).
 \label{eq:prefix-production}
\end{align}

The sums in \eqref{eq:prefix-deficit} and \eqref{eq:prefix-production}
have the same weights. It therefore suffices to compare the production
per unit of entropy deficit of the canonical distributions. We claim
that for $2\le m\le n$ and $0<t,u<1$,
\begin{equation}
 f_m(t)\le f_n(u)\quad\Longrightarrow\quad
 \frac{g_m(t)}{f_m(t)}\ge\frac{g_n(u)}{f_n(u)}.
 \label{eq:prefix-comparison}
\end{equation}
We first show how the claim implies the lemma. Since $\mathbf p$ is
non-increasing, $P_m/m\ge1/n$. We use \eqref{eq:prefix-deficit} to bound
$f_m(t_m)$ and then apply \eqref{eq:prefix-comparison} to each term with $t_m>0$.
This gives
\begin{align*}
 \frac{f_m(t_m)}n &\le\frac{P_m}m f_m(t_m)
 \le\sum_{j=2}^n\frac{P_j}j f_j(t_j)=\frac{f_n(u)}n,\\[2pt]
 \sum_{m=2}^n\frac{P_m}m g_m(t_m)
 &\ge\frac{g_n(u)}{f_n(u)}\sum_{m=2}^n\frac{P_m}m f_m(t_m)
 =\frac{g_n(u)}n=\mathsf J(\mathbf c_{n-1}(u)).
\end{align*}
In the second line, the terms with $t_m=0$ vanish in both sums. Substitution
into \eqref{eq:prefix-production} gives
\[
 \mathsf J(\mathbf p)-\mathsf J(\mathbf c_{n-1}(u))
 \ge\sum_{m=2}^{n-1}\frac{P_m}m f_m(t_m)\ln\frac1{P_m}\ge0.
\]
Since $P_m<1$ for $m<n$, equality requires $f_m(t_m)=0$ for
$2\le m<n$. In other words, averaging the first $n-1$ entries
leaves them unchanged. Thus $p_1=\cdots=p_{n-1}$, and the entropy
constraint gives $\mathbf p=\mathbf c_{n-1}(u)$. The converse is immediate.

\Needspace{23\baselineskip}
It remains to prove \eqref{eq:prefix-comparison}. We first show that
$t\le u$. By \eqref{eq:prefix-derivatives},
\[
 (\ln 2)f_m'(x)=\int_{-1}^{1/(m-1)}\frac{x}{1+sx}\,ds.
\]
Since $m\le n$, the interval of integration for $f_n'$ is contained
in that for $f_m'$. Hence $f_n'\le f_m'$ and
$f_n(t)\le f_m(t)\le f_n(u)$. This proves the assertion.

To compare the ratios in \eqref{eq:prefix-comparison}, we shall
choose $c>0$ depending only on $t$ so that $g_m(t)-cf_m(t)$ is nonnegative and does not
increase when we first replace $m$ by $n$ and then increase $t$ to $u$.

For $f=f_m,f_n,f_m-f_n$, respectively, let $I$ be
$[-1,1/(m-1)]$, $[-1,1/(n-1)]$, or $[1/(n-1),1/(m-1)]$.
The last interval has length zero when $m=n$. Comparing the integrands using
$1-x\le1+sx\le1+x$, we obtain
\begin{gather}
 (\ln 2)f'(x)=\int_I\frac{x}{1+sx}\,ds,\qquad
 (\ln 2)f''(x)=\int_I\frac{1}{(1+sx)^2}\,ds,\notag\\[2pt]
 \frac{f'(x)}{1+x}\le xf''(x)\le\frac{f'(x)}{1-x},
 \qquad 0<x<1.
 \label{eq:prefix-kernel}
\end{gather}

For the first comparison, the lower bound in \eqref{eq:prefix-kernel} gives
\[
 tf'(t)=\int_0^t\bigl(f'(x)+xf''(x)\bigr)\,dx
 \ge\int_0^t\left(1+\frac1{1+t}\right)f'(x)\,dx
 =\left(1+\frac1{1+t}\right) f(t).
\]
In view of \eqref{eq:prefix-derivatives}, take
$c=(-\ln t)\bigl(1+1/(1+t)\bigr)$.
Applying the preceding inequality to $f_m$ and $f_m-f_n$ and
multiplying by $-\ln t$, we obtain
\begin{equation}
 g_m(t)\ge c f_m(t),\qquad
 g_m(t)-g_n(t)\ge c\bigl(f_m(t)-f_n(t)\bigr).
 \label{eq:prefix-lower}
\end{equation}

For the second comparison, we show that $g_n(x)-cf_n(x)$ is
non-increasing on $[t,u]$. Indeed, by the upper bound in
\eqref{eq:prefix-kernel}, for $t\le x\le u$,
\begin{align*}
 \frac{g_n'(x)}{f_n'(x)}
 &=-1+(-\ln x)\left(1+\frac{xf_n''(x)}{f_n'(x)}\right)\\
 &\le -1+(-\ln x)\left(1+\frac1{1-x}\right)\\
 &\le (-\ln x)\left(1+\frac1{1+x}\right)\le c,
\end{align*}
where the penultimate inequality is equivalent to
$2x(-\ln x)\le1-x^2$. This follows from the convexity of $1/s$, since
$-\ln x=\int_x^1\frac{ds}{s}\le\frac{1-x}{2}\bigl(\frac1x+1\bigr)$.
Combining the two comparisons, we obtain
$g_n(u)-cf_n(u)\le g_n(t)-cf_n(t)\le g_m(t)-cf_m(t)$.
The last expression is nonnegative by \eqref{eq:prefix-lower}.
Since $f_n(u)\ge f_m(t)>0$, it follows that
\[
 \frac{g_n(u)}{f_n(u)}
 \le c+\frac{g_m(t)-cf_m(t)}{f_n(u)}
 \le c+\frac{g_m(t)-cf_m(t)}{f_m(t)}
 =\frac{g_m(t)}{f_m(t)}.
\]
This proves \eqref{eq:prefix-comparison} and completes the proof.
\end{proof}

%% file: replacements/lemma24.tex
\begin{proof}
Let $n\ge3$ and let $\mathbf p\in\Delta_n$ have positive entries and
$\mathsf H(\mathbf p)<\log(n-1)$. We first construct a distribution on
$n-1$ symbols with the same entropy as $\mathbf p$. The uniform distribution
on these symbols has larger entropy. Distributing $p_n$ equally among the
first $n-1$ entries gives a distribution of smaller entropy, since after
appending a zero it strictly majorizes $\mathbf p$.

To interpolate in layer coordinates, define $\mathbf q(t)\in\Delta_{n-1}$
for $0\le t\le F_{n-2}(\mathbf p)$ by
\begin{equation}
 F_j(\mathbf q(t))=\min\{F_j(\mathbf p),t\},\quad 0\le j\le n-2,\qquad
 F_{n-1}(\mathbf q(t))=1.
 \label{eq:truncated-layers}
\end{equation}
These coordinates are nondecreasing, and $q_{n-1}(t)=(1-t)/(n-1)>0$
since $F_{n-2}(\mathbf p)<1$. We have $\mathbf q(0)=\mathbf u_{n-1}$.
At $t=F_{n-2}(\mathbf p)$ the first $n-1$
entries retain their successive differences, so
$q_i(t)=p_i+p_n/(n-1)$ for $1\le i<n$. By \eqref{eq:F-decomposition},
$\mathbf q(t)$ is continuous in $t$. Fix $0<t<F_{n-2}(\mathbf p)$ such that
$\mathsf H(\mathbf q(t))=\mathsf H(\mathbf p)$ and write $\mathbf q=\mathbf q(t)$.

Let $k$ be the least $j\in\{1,\ldots,n-2\}$ with $F_j(\mathbf p)\ge t$.
We claim that $p_i>q_i$ for $i\le k$. By \eqref{eq:truncated-layers},
\[
 j(q_j-q_{j+1})=F_j(\mathbf q)-F_{j-1}(\mathbf q)
 \le F_j(\mathbf p)-F_{j-1}(\mathbf p)=j(p_j-p_{j+1}),\quad 1\le j\le n-2,
\]
with equality for $j<k$. Consequently,
\[
 p_1-q_1=\cdots=p_k-q_k\ge p_{k+1}-q_{k+1}\ge\cdots\ge p_{n-1}-q_{n-1}.
\]
If the common difference on the left were nonpositive, we would have
$p_i\le q_i$ for all $i<n$. Thus $\mathbf p\preceq(\mathbf q,0)$,
and the inequality for the first $n-1$ entries is strict since
$\sum_{i=1}^{n-1}p_i=1-p_n<1=\sum_{i=1}^{n-1}q_i$.
Strict Schur concavity would then give
$\mathsf H(\mathbf p)>\mathsf H(\mathbf q)$, a contradiction.
This proves the claim.

To compare $\mathsf J(\mathbf p)$ and $\mathsf J(\mathbf q)$ using the first
$k$ entries, we subtract $\lambda$ times their common entropy from each,
for a constant $\lambda>0$ to be chosen.
Recall that $\mathbf b_j=\mathbf u_j-\mathbf u_{j+1}$.
Inner products with $\log\mathbf p$ and $\log\mathbf q$ are taken in
$\mathbb R^n$ and $\mathbb R^{n-1}$, respectively.
By \eqref{eq:layer-affine} and \eqref{eq:production-formula},
the coefficient of $\langle\mathbf b_j,\log\mathbf q\rangle$ in
$\mathsf J(\mathbf q)-\lambda\mathsf H(\mathbf q)$ is
$\phi(F_j(\mathbf q))$, where $\phi:[0,1]\to\mathbb R$ is given by
$\phi(x)=-x\ln x+\lambda x$ for $x>0$ and $\phi(0)=0$.

For $k\le j\le n-2$, this coefficient is $\phi(t)$, while that of
$\langle\mathbf u_{n-1},\log\mathbf q\rangle$ is $\lambda$.
To make these terms telescope, choose $\lambda=-t\ln t/(1-t)>0$,
so $\phi(t)=\phi(1)=\lambda$.
By concavity, $\phi$ is increasing on $[0,t]$ and
$\phi(x)\ge\phi(t)=\lambda$ for $t\le x\le1$. Hence
\begin{align*}
 \mathsf J(\mathbf p)-\lambda\mathsf H(\mathbf p)
 &=\lambda\langle\mathbf u_n,\log\mathbf p\rangle+
   \sum_{j=1}^{n-1}\phi(F_j(\mathbf p))\langle\mathbf b_j,\log\mathbf p\rangle\\
 &\ge\lambda\langle\mathbf u_k,\log\mathbf p\rangle+
   \sum_{j=1}^{k-1}\phi(F_j(\mathbf q))\langle\mathbf b_j,\log\mathbf p\rangle\\
 &=\sum_{j=1}^k\bigl[\phi(F_j(\mathbf q))-\phi(F_{j-1}(\mathbf q))\bigr]
          \langle\mathbf u_j,\log\mathbf p\rangle.
\end{align*}
Here $F_j(\mathbf p)=F_j(\mathbf q)$ for $j<k$. For $j\ge k$, we used
$\phi(F_j(\mathbf p))\ge\lambda$,
$\langle\mathbf b_j,\log\mathbf p\rangle\ge0$ and
$\mathbf u_n+\sum_{j=k}^{n-1}\mathbf b_j=\mathbf u_k$.
The last equality follows by summation by parts.

For $\mathbf q$, our choice of $\lambda$ gives equality throughout.
The coefficients in the last sum are nonnegative and sum to $\lambda>0$.
Since $\langle\mathbf u_j,\log\mathbf q\rangle=j^{-1}\sum_{i=1}^j\log q_i$,
the claim gives, for $1\le j\le k$,
\[
 \langle\mathbf u_j,\log\mathbf p\rangle-
 \langle\mathbf u_j,\log\mathbf q\rangle
 =\frac1j\sum_{i=1}^j\log\frac{p_i}{q_i}>0.
\]
Since $\mathsf H(\mathbf p)=\mathsf H(\mathbf q)$, we conclude that
$\mathsf J(\mathbf p)>\mathsf J(\mathbf q)$, as desired.
\end{proof}

%% file: ai_statement.tex
\section*{Acknowledgment}
The authors used ChatGPT (OpenAI) to polish the writing throughout the
manuscript and to check the mathematical arguments. ChatGPT also helped
simplify the proof of Theorem~\ref{thm:sharp-surrogate} and develop the
revised proofs of Lemmas~\ref{prop:base-production} and~\ref{prop:support-reduction}.
The authors take full responsibility for the content of the paper.